\documentclass[11pt]{article}

\usepackage[margin=1in]{geometry}
\usepackage{amsmath,amssymb,amsthm,mathtools}
\usepackage{braket}
\usepackage{dsfont}
\usepackage{booktabs}
\usepackage{array}
\usepackage{microtype}
\usepackage{xcolor}
\usepackage{algorithm}
\usepackage[noend]{algpseudocode}
\usepackage{physics}
\usepackage{tikz}
\usetikzlibrary{arrows.meta,positioning,fit,calc,decorations.pathreplacing}
\usepackage{quantikz}
\usepackage[numbers,sort&compress]{natbib}
\usepackage{aliascnt}
\usepackage[hypertexnames=false,pagebackref]{hyperref}
\usepackage[nameinlink,capitalise]{cleveref}
\usepackage{enumitem}
\usepackage{soul}
\usepackage{cancel}
\usepackage[nolist,nohyperlinks]{acronym}
\newacro{IID}[i.i.d.]{independent and identically distributed} 
\newacro{POVM}[POVM]{positive operator-valued measure}
\newacro{CPTP}[CPTP]{completely positive trace-preserving}

\newacro{QC}[QC]{quantum computer}
\acrodefplural{OC}[OC's]{quantum computers}
\newacro{ML}[ML]{machine learning}
\newacro{QML}[QML]{quantum-enhanced machine learning}
\newacro{NISQ}[NISQ]{noisy intermediate-scale quantum}

\newacro{HidQMAB}[HidQMAB]{Hidden Basis Quantum Multi-Armed Bandits}
\newacro{QPE}[QPE]{quantum phase estimation}
\newacro{MAB}[MAB]{multi-arm bandit}

\hypersetup{
  colorlinks=true,
  linkcolor=blue!55!black,
  citecolor=green!40!black,
  urlcolor=blue!55!black
}

\newtheorem{theorem}{Theorem}[section]
\newaliascnt{lemma}{theorem}
\newtheorem{lemma}[lemma]{Lemma}
\aliascntresetthe{lemma}
\newtheorem{proposition}[theorem]{Proposition}
\newaliascnt{corollary}{theorem}
\newtheorem{corollary}[corollary]{Corollary}
\aliascntresetthe{corollary}
\newaliascnt{assumption}{theorem}

\aliascntresetthe{assumption}
\newaliascnt{definition}{theorem}
\newtheorem{definition}[definition]{Definition}
\aliascntresetthe{definition}
\newaliascnt{remark}{theorem}
\newtheorem{remark}[remark]{Remark}
\aliascntresetthe{remark}
\newaliascnt{problem}{theorem}
\newtheorem{problem}[problem]{Problem}
\aliascntresetthe{problem}

\newcommand{\cE}{\mathcal{E}}
\newcommand{\cH}{\mathcal{H}}
\newcommand{\cK}{\mathcal{K}}
\newcommand{\cA}{\mathcal{A}}

\newcommand{\cS}{\mathcal{S}}
\newcommand{\cG}{\mathcal{G}}
\newcommand{\cB}{\mathcal{B}}

\newcommand{\QPE}{\operatorname{QPE}}

\newcommand{\SpecShrink}{\operatorname{SpecShrink}}
\newcommand{\SpecLocate}{\operatorname{SpecLocate}}

\newcommand{\polylog}{\operatorname{polylog}}
\newcommand{\dist}{\operatorname{dist}}

\newcommand{\diag}{\operatorname{diag}}

\newcommand{\eps}{\varepsilon}

\DeclareMathOperator*{\argmax}{arg\,max}

\providecommand{\HidQMAB}{HidQMAB}

\setstcolor{red}

\newcommand{\tO}{\widetilde{O}}       
\newcommand{\Ggs}{\Gamma_{\mathrm{gs}}}
\newcommand{\Dgs}{\Delta_{\mathrm{gs}}}
\newcommand{\deff}{d_{\mathrm{eff}}}

\newcommand{\GTT}{{\tt GTT}}
\newcommand{\pstar}{p_{\star}}
\DeclareMathOperator{\rew}{reward}

\title{Gap-Agnostic Ground-State Preparation via Quantum Bandits}

\author{
  Mohsen Heidari\thanks{Corresponding author: \texttt{mheidar@iu.edu}.}
  \thanks{Department of Computer Science, Indiana University Bloomington, \texttt{\{mheidar, altavak, qzhangcs\}@iu.edu}.}
  \and Mehrdad Moharrami\thanks{Department of Computer Science, University of Iowa, \texttt{moharami@uiowa.edu}.}
  \and Alireza Tavakoli\footnotemark[2]
  \and Qin Zhang\footnotemark[2]
}

\date{}

\begin{document}

\begin{titlepage}
\thispagestyle{empty}

\maketitle
\begin{abstract}
Preparing the ground state of a Hamiltonian is a central task in quantum computation. Existing near-optimal algorithms assume both a known lower bound on the spectral gap and access to an initial state with guaranteed ground-state overlap, and both assumptions can be hard to satisfy. We give ground-state preparation algorithms that require neither. For an $n$-dimensional Hamiltonian $H$ with $\|H\|\le\alpha$, accessed through Hamiltonian evolution, our algorithm prepares a unique ground state using $\widetilde{O}(\alpha\sqrt{d_{\mathrm{eff}}}/\Delta)$ queries, where $\Delta$ is the unknown spectral gap and $d_{\mathrm{eff}}\le n-1$ is an effective excitation dimension that weights each excited level by its inverse squared distance from the ground energy. 
For a class of Hamiltonians, we prove lower bound $\Omega(\alpha\sqrt{d_{\mathrm{eff}}}/\Delta)$ matching this dependence up to polylogarithmic factors. This upper bound is never worse than the cold-start baseline $\widetilde{O}(\alpha\sqrt{n}/\Delta)$ and can be quadratically better. Without any uniqueness promise, we prepare a state whose energy is at most $\varepsilon$ above the ground energy using $\widetilde{O}(\alpha\sqrt{n}/\varepsilon)$ queries, which is optimal up to polylogarithmic factors. When a guiding state with $\gamma>0$ overlap with the ground state is available, our methods exploit it while still requiring no gap bound,  achieving an instance-dependent upper bound $\widetilde{O}((\alpha/\gamma)\sqrt{\mathcal L_H})$, where   $\mathcal L_H$ depends on all excitation levels of $H$. The leading term in this bound never exceeds that of prior gap-free algorithms. Our starting point is a reduction from ground-state preparation to best-arm identification in a new model of hidden-basis quantum multi-armed bandits, in which the arms are unknown orthonormal states rather than named basis states. We solve this problem using a maximally entangled initialization and a  basis-oblivious threshold test, matching the complexity of known-basis quantum best-arm identification up to polylogarithmic factors. The same technique also gives improved bounds for preparing the stationary state of reversible Markov chains.
\end{abstract}

\end{titlepage}

\section{Introduction}
	
	Preparing the ground state of a Hamiltonian $H$ is a fundamental task in quantum information, with applications to quantum algorithms, quantum simulation, quantum chemistry, and condensed-matter physics. In full generality, the problem is computationally hard: even the gapped threshold testing of the ground energy of $H$ is QMA-complete~\cite{Kitaev2002}. Efficient ground-state preparation therefore requires some prior information or additional structure.
	
	Most existing near-optimal algorithms rely on three assumptions about $H$:
	(i) the spectrum of $H$ lies in a known bounded interval; after a known energy shift, we write this as $\operatorname{spec}(H)\subseteq[-\alpha,\alpha]$ for a known normalization factor $\alpha>0$;
	(ii) a known lower bound $\Delta$ on the spectral gap, i.e., the difference between the two smallest eigenvalues of $H$; and
	(iii) access to an efficiently preparable initial state whose ground-state overlap amplitude is at least a known value $\gamma>0$.
	Under Assumptions~(i)--(iii), Lin and Tong~\cite{LT20} gave an algorithm that outputs a state with fidelity at least $1-\epsilon$ of the ground state using $\tO\bigl(\frac{\alpha}{\gamma\Delta}\bigr)$ queries to a block encoding of $H$ with normalization factor $\alpha$. Recent work has sharpened this result by removing the remaining $\log(1/\gamma)$ overhead and obtaining the optimal query complexity~\cite{ChenGaoWangZhou2026,JefferySommaWitteveenDeWolf2026}, as well as by achieving near-optimal scaling using only uncontrolled Hamiltonian evolution~\cite{Patel2026}. All of these results, however, need the three assumptions above.

        These assumptions are natural when problem-specific information is available, but they can be difficult to satisfy when little is known a priori about the ground state or the low-energy spectrum. Estimating gaps of finite local Hamiltonians is subject to computational hardness results~\cite{Ambainis2014,Gharibian2019}. Separately, undecidability of the spectral gap has been established for families of lattice Hamiltonians in the thermodynamic limit~\cite{Cubitt2015}; that result does not assert undecidability for a specified finite-dimensional matrix. Finding an initial state with nonnegligible ground-state overlap can also be difficult. For example, the Hartree--Fock state, a common initialization in quantum chemistry, can have poor ground-state overlap for strongly correlated systems, including molecules with stretched bonds or transition-metal centers~\cite{Fomichev2024,Kohn1999,Wang2008}. Thus, neither a useful gap bound nor a guaranteed-overlap initial state may be readily available. This leads us to ask:
        
	\begin{quote}
		\emph{Can we prepare a ground state from a basis-independent initialization, without a supplied guiding state or known spectral-gap bound, while obtaining a query complexity that adapts to the entire excitation spectrum?}
	\end{quote}
	
	We answer this question by developing ground-state preparation algorithms that require neither Assumption~(ii) nor Assumption~(iii). Under Assumption~(i), our access model is Hamiltonian evolution in the form of the phase oracle {$W_H = e^{i\tau H}, \tau = \Theta(1/\alpha),$ where $\tau$ is the evolution time. We assume access to $W_H$, $W_H^\dagger$, and controlled versions of both; one controlled use of $W_H$ or $W_H^\dagger$ counts as one query.\footnote{A block encoding of $H$ with normalization factor $\alpha$ can approximate a controlled $W_H$ to operator-norm error $\nu$ with $O(\log(1/\nu))$ queries by Hamiltonian simulation~\cite{GSLW19}. Applying this reduction to an adaptive algorithm also requires an explicit precision budget over all its (possibly restarted) queries; the stated theorems count exact phase-oracle calls.}
    This access model is standard and can often be implemented efficiently for structured Hamiltonians, including sums of efficiently implementable Pauli operators and sparse Hamiltonians with efficiently computable entries}~\cite[Section~7]{LT20}; see also~\cite{GSLW19}.

	\paragraph{Ground-state preparation without a known gap bound.}
	Let $H$ act on a known $n$-dimensional Hilbert space, where $n\ge2$, with
	\begin{eqnarray*}
		H=\sum_{j=0}^{n-1} E_j\ketbra{\phi_j},
		\qquad E_0\le E_1\le\cdots\le E_{n-1}.
	\end{eqnarray*}
	We consider two settings: a unique ground state, for which $E_0<E_1$, and a possibly degenerate ground space.
	For a unique ground state, define the spectral gap, the spectral complexity, and the effective excitation dimension by
	\begin{eqnarray*}
		\Dgs:=E_1-E_0,
		\qquad
		\Ggs:=\sum_{j=1}^{n-1}\frac{1}{(E_j-E_0)^2},
		\qquad
		\deff:=\Dgs^2\Ggs.
	\end{eqnarray*}
	Here $1\le\deff\le n-1$, and $\Ggs$ captures the entire excitation spectrum by weighting each excited eigenstate by the inverse square of its energy above the ground state.
	
	Our first main result gives a near-optimal algorithm for preparing a unique ground state.
	\begin{theorem}[abbreviated]
		\label{thm:ground}
Suppose $\norm{H}\le\alpha$ and has a unique ground state
$\ket{\phi_0}$ with possibly unknown gap $\Dgs>0$.
For every $\epsilon,\delta\in(0,1/3)$, an algorithm
outputs, with probability at least $1-\delta$, a state
$\rho$ satisfying
$\bra{\phi_0}\rho\ket{\phi_0}\ge1-\epsilon$, using
	\begin{eqnarray*}
			O\!\left(
			\alpha\sqrt{\Ggs}\,
			\polylog\!\left(\frac{n\alpha}{\delta\epsilon\Dgs}\right)
			\right)
			=\tO\!\left(\frac{\alpha}{\Dgs}\sqrt{\deff}\right)
		\end{eqnarray*}
		expected queries. Moreover, there are families of Hamiltonians for which the query complexity is optimal up to polylogarithmic factors.

	\end{theorem}
	The reason the $\Ggs$ appears in the query complexity is because we use a  ``variable-time" threshold test followed by a variable-time amplification (see \cite{Ambainis2012} for the notion of variable-time quantum algorithms). The use of variable-time algorithms is crucial because their cost depends on the stopping time of the branches (eigenstates), rather than the worst-case stopping time.  We show that the stopping time of each branch is related to the inverse of its energy gap $E_j-E_0$. Hence, eigenstates far from the ground state stop quickly, while those close to the ground state require more queries, leading to the dependence on $\Ggs$.

	The algorithm in Theorem~\ref{thm:ground} is \emph{gap-agnostic}: its complexity adapts to the spectrum through $\Ggs$, yet it requires no prior knowledge of $\Dgs$, $\Ggs$, or bounds on either quantity. For comparison, given an initial state with overlap amplitude $\gamma$ and the most favorable gap bound $\Delta=\Theta(\Dgs)$, the algorithms of~\cite{LT20,ChenGaoWangZhou2026,JefferySommaWitteveenDeWolf2026,Patel2026} use $\tO(\alpha/(\gamma\Dgs))$ queries, whereas our algorithm uses $\tO(\alpha\sqrt{\deff}/\Dgs)$ queries without either input. After matching access models and suppressing logarithmic factors, the ratio of our upper bound to the guided-state upper bound is \(\gamma\sqrt{d_{\rm eff}}\). Our upper bound is smaller when \(\gamma\sqrt{d_{\rm eff}}\ll1\).
	
	The canonical low-overlap setting is a \emph{cold start}, in which no problem-specific information about the ground state is available. A natural Hamiltonian-independent initialization is a maximally entangled state of the system and an $n$-dimensional reference register. This state assigns weight $1/n$ to every eigenstate of $H$, so $\gamma=1/\sqrt n$ and existing algorithms use $\tO(\alpha\sqrt n/\Dgs)$ queries. Theorem~\ref{thm:ground} replaces $\sqrt n$ by $\sqrt{\deff}$. Because $\deff\le n-1$, our bound is never worse than this baseline up to polylogarithmic factors, and it improves on the baseline by a factor of $\sqrt{n/\deff}$ whenever $\deff\ll n$. For example, suppose that all but $O(1)$ excited levels lie at least $c\alpha$ above $E_0$ for some constant $c>0$, while $\alpha/\Dgs=\Theta(\sqrt n)$. Then $\deff=O(1)$, and the query complexity decreases quadratically, from $\tO(n)$ to $\tO(\sqrt n)$. This improvement does not contradict the known $\Omega(\alpha/(\gamma\Dgs))$ lower bound for algorithms with the guided state~\cite{SommaDeWolf2026}, as that bound is the worst case setting, whereas Theorem~\ref{thm:ground} is instance dependent. The two bounds coincide when $\deff=\Theta(1/\gamma^2)$. For example, viewing Grover's unstructured search as a ground state preparation, $E_0=0$ and all $n-1$ excited levels have energy $E_j=1$, so with maximally entangled initialization, $\gamma=1/\sqrt n$ and $d_{\rm eff}=n-1$.
	
	\smallskip
	
	We next consider Hamiltonians with a degenerate ground space or an arbitrarily small spectral gap. As $\Dgs\to0$, the preceding query complexity diverges, and the goal of preparing a state close to one particular ground state becomes less appropriate. Inspired by the probably approximately correct (PAC) framework in bandit theory~\cite{EvenDar2002}, we instead seek a state whose expected energy is at most $\varepsilon$ above the ground energy $E_0$. Such a state need not be close to any particular ground state, but it is guaranteed to have low energy. The following theorem gives a near-optimal query complexity for this PAC objective without any uniqueness promise.
	
	\begin{theorem}[abbreviated]
		\label{thm:pac}
			For any $H, \norm{H}\le \alpha$ with possibly non-unique ground states, there exists a quantum algorithm that, with high probability, outputs a state with expected energy at most $E_0+\varepsilon$ using 
			\begin{eqnarray*}
			O\!\left(
			\frac{\alpha\sqrt n}{\varepsilon}\,
			\polylog\!\left(\frac{n\alpha}{\delta\varepsilon}\right)
			\right)=\tO\!\left(\frac{\alpha\sqrt n}{\varepsilon}\right)
		\end{eqnarray*} 
			queries. Moreover, for any $n\ge 4$,   $\alpha>0$, and $0<\varepsilon<\alpha/4$, there is a family of Hamiltonians with $\lVert H\rVert\le\alpha$ such that any algorithm preparing a state of expected energy at most $E_0+\varepsilon$ requires $\Omega(\alpha\sqrt n/\varepsilon)$  queries.
	\end{theorem}
	
	\paragraph{Warm starts without a gap bound.}
A good initial state can help even when Assumption~(ii) does not hold. Suppose, as in Assumption~(iii), that we have coherent access to a unitary preparing $\ket{\psi_0}=\sum_j c_j\ket{\phi_j}$, whose overlap amplitude with the ground space is at least $\gamma$. We assume no known bound on the spectral gap, and the ground space may be degenerate. For an accuracy $\varepsilon>0$, define
\[
	\mathcal L_H(\eps,\ket{\psi_0}) := \sum_j \frac{|\braket{\psi_0}{\phi_j}|^2}{(\max\{\eps, E_j-E_0\})^2}
\]

	\begin{theorem}[abbreviated]\label{thm:gap-free-guided-state-main-result}
			For any $H, \norm{H}\le \alpha$, there exists a quantum algorithm that, given access to an initial state $\ket{\psi_0}$ with ground-state overlap $\ge \gamma$, prepares a state with expected energy at most $E_0+\varepsilon$ using $\tO\bigl((\alpha/\gamma)\sqrt{\mathcal L_H(\varepsilon,\ket{\psi_0})}\bigr)$ queries.
	\end{theorem}

In addition to this result,  we show that the ground energy $E_0$ can also be estimated to additive
error $\varepsilon$ at the query cost with the same leading factor.
Since $\mathcal L_H(\varepsilon,\ket{\psi_0})
\le\varepsilon^{-2}$, its worst-case bound is
$\tO(\alpha/(\gamma\varepsilon))$.
Separately, when a positive gap lower bound $\Delta$ is known,
\cref{cor:Low-energy state preparation} gives ground-state
fidelity $1-\epsilon$ at leading query cost
$\tO((\alpha/\gamma)
\sqrt{\mathcal L_H(\Delta,\ket{\psi_0})})$.
If the actual ground-state amplitude satisfies
$|c_0|=\Theta(\gamma)$, the total squared overlap with
excited states below $E_0+K\Delta$ is $O(\gamma^2)$, and
$K=\Omega(1/\gamma)$, this leading cost becomes
$\tO(\alpha/\Delta)$, yielding to a $1/\gamma$ improvement (see
\cref{prop:warm-favorable-spectrum}).
	
	\paragraph{Our approach.}
	Our starting point is a connection between ground-state preparation and quantum \emph{best-arm identification} (BAI) in \ac{MAB}: the unknown energy eigenstates play the role of arms, and the ground state plays the role of the best arm. 
    Existing quantum BAI algorithms, notably that of Wang, You, Li, and Childs~\cite{WYLC21}, assume named arms in the computational basis and already achieve a $\tO(\sqrt\Gamma)$ query bound. Here, arms are hidden, as the learner can neither name nor index an individual arm. We therefore formulate a hidden-basis version of quantum BAI.     
    Our contribution is to implement the required initialization and threshold operations without knowing their basis, then use the lifted algorithm to obtain an excitation-profile bound. 
	The ingredients are simple: A maximally entangled input assigns equal squared weight to every hidden eigenstate, while a branch-preserving Grover iterate permits coherent reward tests without mixing those states. Surprisingly, this simple technique not only removes two strong assumptions made in prior work, Assumptions~(ii) and~(iii), but also improves on existing algorithms. Although ground-state preparation has been studied extensively, we are not aware of any previous algorithm that removes both assumptions while obtaining near-optimal query complexity. We also  study the gap-agnostic guided-state variant (that is, only Assumption (ii) is removed) and  develop a weighted threshold test and a separate best-reward estimation procedure.

	\paragraph{From best-arm identification to hidden-basis quantum bandits.}
	We now make this connection precise. In classical BAI, each of $n$ arms produces independent rewards in $[0,1]$ with an unknown mean $p_j$. A Bernoulli arm, for example, returns one with probability $p_j$ and zero otherwise. In the fixed-confidence setting, the learner seeks to identify the unique best arm $j^\star$ with probability at least $1-\delta$ while using as few samples as possible. The standard gap-dependent instance complexity is
	\begin{eqnarray*}
		\Gamma:=\sum_{j\ne j^\star}\frac{1}{(p_{j^\star}-p_j)^2}.
	\end{eqnarray*}
	Classical algorithms use $\tO(\Gamma)$ samples, and matching gap-dependent lower bounds hold for Bernoulli arms~\cite{MT04,EMM06}. Thus, $\Gamma$ captures the difficulty of distinguishing the best arm from each competitor, rather than charging every arm according to the smallest reward gap.
	
    A quantum oracle that queries arms in superposition was introduced in~\cite{WYLC21}. In its simplest Bernoulli form, the oracle acts as
	\begin{eqnarray*}
		\mathcal O\ket{j}\ket{0}
		=\ket{j}\bigl(\sqrt{1-p_j}\ket{0}+\sqrt{p_j}\ket{1}\bigr).
	\end{eqnarray*}
	That work gave an $\tO(\sqrt\Gamma)$-query algorithm and a matching lower bound up to logarithmic factors, a quadratic improvement over the classical gap-dependent complexity. A crucial feature of this model is that the selector states $\ket{j}$ are known computational-basis states: the learner can prepare and query any named arm.
	
	To model arms that cannot be named in this way, we introduce \emph{hidden-basis quantum multi-armed bandits} (\emph{HidQMAB}). The arms still form an orthonormal selector basis, but this basis is internal to the environment and unknown to the learner.
	
	\begin{definition}[HidQMAB]
		\label{def:hidqmab}
		Let $I$ be an $n$-dimensional selector register and $A$ an arm register. A hidden-basis environment is a unitary $\mathcal E$ such that
		\begin{eqnarray*}
			\mathcal E\ket{\phi_j}_I\ket{0}_A
			=\ket{\phi_j}_I\ket{\mathrm{arm}_j}_A,
			\qquad j\in\{1,\ldots,n\},
		\end{eqnarray*}
		for an unknown orthonormal basis $\{\ket{\phi_j}\}_{j=1}^n$ and unknown normalized arm states $\ket{\mathrm{arm}_j}$. A known projector $\Pi$ on $A$ represents the reward-one outcome, and
		\begin{eqnarray*}
			p_j:=\bra{\mathrm{arm}_j}\Pi\ket{\mathrm{arm}_j},
			\qquad p_\star:=\max_j p_j.
		\end{eqnarray*}
		The learner has controlled access to $\mathcal E$ and $\mathcal E^\dagger$ and can implement the known reward reflection $I_I\otimes(2\Pi-I_A)$. Each use of $\mathcal E$ or $\mathcal E^\dagger$, including a controlled use, counts as one environment query. The learner is given neither a description of the selector basis nor an operation that prepares $\ket{\phi_j}$ from its index $j$.
		
		If the best arm $j^\star$ is unique, the task is to prepare, with probability at least $1-\delta$, a state $\rho$ such that $\bra{\phi_{j^\star}}\rho\ket{\phi_{j^\star}} \geq 1 - \epsilon$. For arbitrary rewards, including ties, the $(\epsilon,\delta)$-PAC task is to output, with probability at least $1-\delta$, a pure query state
		\begin{eqnarray*}
			\ket{\omega}_{IA}=\sum_j a_j\ket{\phi_j}_I\ket{0}_A,
			\qquad \text{where} \ \sum_j|a_j|^2=1,
		\end{eqnarray*}
		whose expected reward satisfies
		\begin{eqnarray*}
			\rew(\omega)
			:=\bra{\omega}\mathcal E^\dagger(I_I\otimes\Pi)\mathcal E\ket{\omega}
			=\sum_j|a_j|^2p_j
			\ge p_\star-\epsilon.
		\end{eqnarray*}
	\end{definition}
	
	\Cref{def:hidqmab} contains the oracle model of~\cite{WYLC21} as the special case in which the hidden basis is the computational basis.
	
	Our main tool solves HidQMAB with the same leading gap dependence as known-basis quantum BAI. If $j^\star$ is unique, let $\Delta_{\mathrm{arm}}:=p_\star-\max_{j\ne j^\star}p_j$, and let $\Gamma$ be as defined above. Our algorithm for the unique-best-arm task then uses an expected
	\begin{eqnarray*}
		O\!\left(\sqrt\Gamma\,
		\polylog\!\left(\frac{n}{\delta\epsilon\Delta_{\mathrm{arm}}}\right)\right)
	\end{eqnarray*}
	environment queries, without prior knowledge of the reward gaps or $\Gamma$. When ties are allowed, an $(\epsilon,\delta)$-PAC query state can be prepared using
	$O\bigl((\sqrt n/\epsilon)\polylog(n/(\delta\epsilon))\bigr)$ queries. Thus, hiding the selector basis increases neither upper bound by more than polylogarithmic factors.
	
	\paragraph{Ground states as hidden best arms.}
	Ground-state preparation fits the HidQMAB model by treating the energy
eigenstates of $H$ as hidden arms. Let $A$ be a one-qubit arm register,
and set $W_H=e^{i\tau H}$ with $\tau=\pi/(4\alpha)$. To construct the
environment, apply a Hadamard gate to $A$, then an $S$ gate to $A$ and
$W_H$ controlled by $A$, and finally a second Hadamard gate to $A$.
Taking $|0\rangle_A$ as the reward outcome, lower-energy eigenstates
receive higher rewards, so a unique ground state is the unique best
arm. Each call to the environment uses one controlled $W_H$ query
(or one controlled $W_H^\dagger$ query for its inverse). The PAC task
corresponds to preparing a state with nearly minimal expected energy.
	
	\paragraph{Application of HidQMAB to stationary-distribution preparation for reversible Markov chains.}
	As a further application, our framework prepares the coherent stationary state of an ergodic, lazy, reversible Markov chain. The resulting complexity depends on the full profile of the walk phases rather than only on the smallest nonzero phase. Consequently, it can improve substantially on the usual gap-only cold-start bound when only a small number of modes relax on the slowest time scale (see \cref{thm:markov-phase}).

\subsection{Related Work}
\label{sec:related-work}

\paragraph{Ground-state preparation.} 
The ground-state preparation algorithms discussed below all work under Assumptions~(i)--(iii) from the introduction, and some of them also assume
(iv) a known threshold $\mu$ inside the spectral gap, i.e., $E_0\le\mu-\Delta/2\le\mu+\Delta/2\le E_1$. Earlier cold-start spectral filtering is discussed separately.
Two access models are common, each in a controlled or an uncontrolled form: a block encoding of $H$ with normalization $\alpha$, together with its inverse, and Hamiltonian evolution $e^{\pm i\tau H}$ for a time $\tau=\Theta(1/\alpha)$, which includes our phase oracle $W_H$ up to a known global phase.

Poulin and Wocjan~\cite{PW09} previously studied preparation of low-energy states from random or randomly chosen stabilizer inputs, using phase-estimation-based spectral filtering and amplification without a supplied guiding state. Cold-start filtering is therefore not itself new. The distinction sought here is an algorithm that, for a unique ground state, needs neither a supplied gap bound nor a guide and whose query cost adapts to the sum of inverse squared excitation gaps. Their filtering method does not establish the spectral-profile theorem stated here.

\cite{KerznerEtAl2024} also use a maximally entangled uniform initialization to estimate the smallest eigenvalue and prepare a state with constant weight in a low-energy subspace, using
$\widetilde O(\sqrt n/\varepsilon)$  queries to a sparse matrix oracle.
Their low-energy-subspace guarantee and access model differ from
ours. In particular, our bound scales as
$\widetilde O(\alpha\sqrt{\Gamma_{\mathrm{gs}}})$.

Ge, Tura, and Cirac~\cite{GeTuraCirac2019} filtered the initial state using linear combinations of time evolutions; when the ground energy is unknown, their approach uses $\widetilde O(\alpha^{3/2}/(\gamma\Delta^{3/2}))$ queries~(see the comparison table in \cite{LT20}). Lin and Tong~\cite{LT20} instead implemented the filter by quantum singular value transformation~\cite{GSLW19}, reaching the near-optimal scaling discussed in the introduction. Under the additional Assumption~(iv), Dong, Lin, and Tong~\cite{DongLinTong2022} obtained the same scaling from controlled Hamiltonian evolution using only $O(1)$ ancilla qubits.

The query complexity of this problem has since been characterized more sharply. For ground-state energy estimation, Mande and de Wolf~\cite{MandeDeWolf2026} studied tight query bounds for phase estimation with advice, giving matching lower bounds whenever one of the overlap, the precision, and the failure probability is held constant; Jeffery and Witteveen~\cite{JefferyWitteveen2026} obtained an optimal algorithm; and Somma and de Wolf~\cite{SommaDeWolf2026} proved a lower bound that holds jointly in all three parameters and also applies to ground-state preparation. For ground-state preparation itself, Jeffery, Somma, Witteveen, and de Wolf~\cite{JefferySommaWitteveenDeWolf2026} derived error-dependent lower bounds and a query-optimal algorithm with Hamiltonian-evolution access, and Chen, Gao, Wang, and Zhou~\cite{ChenGaoWangZhou2026} gave an optimal algorithm under Assumption~(iv). Together with the lower bound of~\cite{SommaDeWolf2026}, these results show that $\Theta\bigl(\frac{\alpha}{\gamma\Delta}\log\frac{1}{\epsilon}\bigr)$ queries are necessary and sufficient in the worst case to prepare the ground state to error~$\epsilon$. Chen, Gao, Wang, and Zhou further showed that the expected number of queries can be reduced to $O\bigl(\frac{\alpha}{\Delta}(\frac{1}{\gamma}+\log\frac{1}{\epsilon})\bigr)$, with a matching lower bound. Patel, Flammia, and Garcia-Patron~\cite{Patel2026} showed that, up to logarithmic factors, controlled access is not needed: using only uncontrolled evolution, they obtain $\widetilde O(\alpha/(\gamma\Delta))$ queries with coherent access to the initial-state preparation unitary, and $\widetilde O(\alpha/(\gamma^2\Delta))$ queries with only fresh copies of the initial state. These results essentially settle the dependence on the guiding-state overlap, the minimum gap, and the output accuracy in their respective access models. 
Our results for the unique ground state preparation remove Assumptions~(ii)--(iv) altogether.

\paragraph{Quantum multi-armed bandits.}
The closest algorithmic precursor is Wang, You, Li, and Childs~\cite{WYLC21}: their labeled-arm algorithm already obtains the $\tO(\sqrt\Gamma)$ query dependence from variable-time amplitude amplification~\cite{Ambainis2012} and amplitude estimation. The task here is to realize its required primitives when the arms are unknown eigenstates and the output is a quantum state rather than a label.
Other work on quantum bandits considers different objectives and oracle models. \cite{WanEtAl2023} study regret minimization with individually accessible quantum reward oracles and obtain logarithmic dependence on the time horizon. Buchholz, K\"ubler, and Sch\"olkopf~\cite{BuchholzKueblerSchoelkopf2025} show that the quantum speedup can disappear when access to reward randomness is restricted to quantum-channel oracles, even with coherent access to the arms. \cite{WangEtAl2025} study best-arm identification with weak and constrained quantum oracles, and Liu, Li, and Lui~\cite{LiuLiLui2026} establish minimax lower bounds on the regret of quantum multi-armed bandits.

In all of these models, the arms carry known classical labels. In HidQMAB (\cref{def:hidqmab}), by contrast, the arm basis is hidden inside the environment, so known-basis techniques that prepare or mark an arm by its index do not apply directly.

\section{Technical Overview}
\label{sec:technical-overview}
Our main technical contribution can be summarized as the formulation of \HidQMAB{} and the reduction of  the ground state preparation   to \HidQMAB{}.
\paragraph{Basis-free Initialization.}
The first obstacle is initialization with non-zero overlap with the ground state.  Our objective is to prepare a state that assigns equal weight to all the unknown basis states $\{\ket{\phi_j}: j\in [n]\}$ of $H$.  We solve this by preparing a maximally entangled state on a reference system $R$ and a system $I$ on which the unknown Hamiltonian acts.  Let $\{\ket{i}: i\in [n]\}$ be the computational basis for the system $I$. Then we can prepare the maximally entangled state (e.g., by preparing Bell pairs):
\begin{equation*}
  \ket{\Phi_n}_{RI} := \frac{1}{\sqrt n}\sum_{k\in [n]}\ket{k}_R\ket{k}_I.
\end{equation*}
Then by the transpose trick, the same state can be expressed in the unknown energy eigenbasis $\{\ket{\phi_j}: j\in [n]\}$ of  $H$ as
\begin{equation*}
  \label{eq:overview-hidden-uniform}
  \ket{\Phi_n}_{RI} = \frac{1}{\sqrt n} \sum_{j\in [n]}\ket{\phi_j^*}_R\ket{\phi_j}_I.
\end{equation*}

\paragraph{Hidden-branch Grover iteration.} 
 Applying $\cE$ to registers $I$  and $A$ of $\ket{\Phi_n}_{RI}\ket{0}_A$ gives $\frac{1}{\sqrt n}\sum_{j\in [n]}|\phi_j^*\rangle_R\ket{\phi_j}_I\ket{\mathrm{arm}_j}_A$. To estimate rewards coherently, we need an iterate that does not mix the hidden branches.  Reflecting about the global state $\ket{\Phi_n}_{RI}\ket0_A$ inside the phase-estimation iterate would mix them.  Instead, we use the following reflection about the full image of the zero-arm subspace, followed by the reward reflection:
\begin{equation}\label{eq:branch preserving Grover}
  Q:=-\cE  \qty(I_{IA}-2(I_I\otimes\ketbra0_A)) \cE^\dagger \qty(I_{IA}-2(I_I\otimes\Pi_A)).
\end{equation}
The first reflection flips the subspace spanned by \(\{|\phi_j\rangle_I|\mathrm{arm}_j\rangle_A : j \in [n]\}\) and the second reflection is about the reward subspace.  We show that this Grover iterate preserves each hidden branch $\ket{\phi_j}_I\ket{\mathrm{arm}_j}_A$ and acts as a rotation in the two-dimensional subspace spanned by $\ket{\phi_j}_I\ket{\mathrm{arm}_j}_A$ and $\ket{\phi_j}_I\Pi_A\ket{\mathrm{arm}_j}_A$.  The rotation angle is different for each hidden branch and is determined by $p_j$.  As a result, $Q$ can be written as a direct sum  $Q=Q_1\oplus \cdots \oplus Q_n$, where $Q_j$ acts on the $j$'th subspace. This  rotation supplies phases for reward tests; variable-time amplification of their success flag subsequently concentrates weight on the best branch.

\paragraph{From oracle MAB to \HidQMAB{}.} 
Next, we implement a branch-preserving gapped threshold test using phase estimation, a reversible comparison, and uncomputation (see, for example, \cite[Lemma 22]{Childs2017}). Given $\tau\in[0,1]$, $\epsilon\in(0,1/2)$, and $a\in(0,1/4)$, we construct a unitary ${\tt GTT}(\epsilon,a,\tau)$ acting on registers $I$, $A$, $C$, and $P$. For any normalized input supported on a single hidden-branch subspace, with $C$ and $P$ initialized to $\ket{0}$, if $p_j\geq\tau+\epsilon$, the output component with $C=1$ has norm at most $a$; if $p_j\leq\tau-\epsilon$, the output component with $C=0$ has norm at most $a$. Thus, $C=0$ denotes the high-reward outcome and $C=1$ the low-reward outcome. The test preserves each hidden-branch subspace and can be implemented using $O(\epsilon^{-1}\log(1/a))$ queries to $\cE$ and $\cE^\dagger$.

We then modify the algorithm of \cite{WYLC21} so it can be used in the hidden-branch (unknown basis) setting. The algorithm of \cite{WYLC21} uses a gapped threshold test to identify the best arm.  In our case, we use the branch-preserving gapped threshold test to identify the best hidden branch. Using this approach,   Algorithm $\cA$, {\tt Estimate} and {\tt Amplify}  of \cite{WYLC21} are generalized to the hidden basis setting. Moreover, the original outer loop of \cite{WYLC21} is modified by capped and restarting  to ensure that the algorithm terminates almost surely. We show that the modified algorithm can find the best hidden branch in \HidQMAB{} with high probability as stated in \cref{thm:QBAI}.  

The modified algorithm uses the branch-preserving gapped threshold test to find $\mu, \Delta \in [0,1]$ so that $p^*\ge \mu+\frac{\Delta}{2} \ge \mu-\frac{\Delta}{2} \ge p_j$ for all $j\neq j^*$, and $\Delta$ is promised to be at least  $\frac{3}{10}\Delta_{\mathrm{arm}}$, where $\Delta_{\mathrm{arm}}$ is the gap between the best and second-best hidden branches. As a byproduct of this approach, we can resolve a stronger version of Assumption (ii).  Then the algorithm uses amplitude amplification to prepare a state with high overlap with the best hidden branch.

For a Hamiltonian with a unique ground state, the largest reward corresponds to its lowest eigenvalue.  No gap lower bound or guiding state is supplied to that algorithm; its expected query cost depends on the full excitation spectrum.

\section{Hidden-Basis QMAB}\label{sec:QMAB}
Consider the \HidQMAB{} problem in \cref{def:hidqmab}. Our goal is to efficiently find the arm with the highest reward $p^*$.  

\subsection{Ground State Preparation As A Special Case}
\label{subsec:GSP to QMAB}
The motivation for the best arm formulation is that the ground state preparation can be reduced to the  best arm identification problem. We show how one controlled Hamiltonian evolution and one ancilla qubit define a \HidQMAB{} environment whose best arm is the ground state. 
\begin{lemma}\label{lem:Hamiltonian to QMAB}
For any Hamiltonian $H$ with $\norm{H}\le \alpha$, there is a \HidQMAB{} environment $\cE_H$ using one ancilla qubit and one controlled query to $W_H=e^{i\tau H}$ with $\tau = \frac\pi{4\alpha}$ such that the arms are the eigenstates of $H$ with the best arm being the ground state, and with  reward gaps $c \frac{E_j-E_0}{\alpha} \le p_\star-p_j \le C \frac{E_j-E_0}{\alpha}$ for universal constants $c$ and $C$, hence preserving the energy gaps.  Controlled versions of $\cE_H$ and $\cE_H^\dagger$ can each be implemented with one controlled query to $W_H$ and its inverse.
   
\end{lemma}
\begin{proof}
 We can construct the controlled version of the unitary
    \[
        iW_H := \exp\!\left(\frac{i\pi}{2}\left(I+\frac{H}{2\alpha}\right)\right).
    \]
    using  $S$ gate on a control qubit register $A$, as $(S_A\otimes I_I)(\operatorname{ctrl}\text{-}W_H)_{AI}$, where $\operatorname{ctrl}\text{-}W_H$ denotes the controlled version of $W_H$.
    Let $\mathsf{Had}_A$ denote the Hadamard gate on  $A$ register. Define
    \begin{equation*}
        \label{eq:ce-h}
        (\mathsf{Had}_A\otimes I_I)\,
        (S_A\otimes I_I)(\operatorname{ctrl}\text{-}W_H)_{AI}\,
        (\mathsf{Had}_A\otimes I_I).
    \end{equation*}
    Direct calculation shows that $\cE_H$ maps the input state $|\phi_j\rangle_I|0\rangle_A$ to $|\phi_j\rangle_I|\mathrm{arm}_j\rangle_A$, where
    \[
        |\mathrm{arm}_j\rangle_A
        =\frac{1+e^{i\vartheta_j}}{2}|0\rangle_A
         +\frac{1-e^{i\vartheta_j}}{2}|1\rangle_A,
    \]
    where $\vartheta_j := \frac\pi 2\left(1+\frac{E_j}{2\alpha}\right)$. Taking the reward projector to be $\Pi=|0\rangle\langle0|_A$ gives
    $
        p_j
        =\langle\mathrm{arm}_j|\Pi|\mathrm{arm}_j\rangle
        =\cos^2\!\left(\frac{\vartheta_j}{2}\right).
        $
        Therefore, $p_\star$ corresponds to $\vartheta_\star$,corresponding to the minimum eigenvalue of $H$.
        Taking the derivative of $p_j$ as a function of $E_j$ is $-\frac{\pi}{8\alpha}\sin(\vartheta_j)$ which belongs to $[-\frac{\pi}{8\alpha}, -\frac{\pi}{8\sqrt2 \alpha}]$, since $\vartheta_j \in [\frac{\pi}{4}, \frac{3\pi}{4}]$.
  Therefore, from Taylor's theorem 
        \begin{align*}
          \frac{\pi}{8\alpha\sqrt2}\le \frac{p_\star-p_j}{E_j-E_\star} \le \frac{\pi}{8\alpha}
        \end{align*}
        where we used the fact that $\vartheta \in [\frac{\pi}{4}, \frac{3\pi}{4}]$.
    We can construct the controlled version of $\cE_H$ by adding a control qubit to each gate in the above circuit.  
\end{proof}

As a result the best arm corresponds to  the ground state of $H$. From this observation, we study the \HidQMAB{} problem as a generalization of the ground state preparation task.

\subsection{Hidden-Basis Best Arm Identification}
We aim to solve the following formalized problem. 
\begin{problem}\label{def:Q BAI}
  Given $\epsilon, \delta>0$, and controlled access to a \HidQMAB{} environment $\cE$ as in \cref{def:hidqmab}, and its inverse $\cE^\dagger$, with probability at least $1-\delta$, output a state $\rho_{I}$ on the input register $I$ such that $\tr(\rho_I\ketbra{\phi_{j^*}})\geq 1- \epsilon$, where $j^*=\argmax_{j\in[n]}p_j$.  The query complexity of an algorithm is the number of controlled queries to $\cE$ and $\cE^\dagger$.
\end{problem}

Because no initial state is promised, to solve \cref{def:Q BAI}, we first prepare a uniform superposition over the unknown basis states $\{\ket{\phi_j}: j\in[n]\}$ of the input register $I$. For that we present the following lemma which implies that this can be done simply by preparing a maximally entangled state on $I$ and a reference register $R$ of the same dimension. 
 
\begin{lemma}[Uniform superposition in hidden basis]\label{lem:uniform-eigenbasis}
  Let $\{\ket{i}, i\in [n]\}$ be a known basis of an $n$-dimensional Hilbert space $\cH_I$ and $\ket{\Phi}_{RI} := \frac1{\sqrt n}\sum_{i=1}^n\ket{i}_R\ket{i}_I$ be the maximally entangled state on $\cH_R\otimes \cH_I$, where $\cH_R$ is a reference Hilbert space with dimensionality at least $n$.  Then for every orthonormal basis $\{\ket{\phi_j}, j\in [n]\}$ of $\cH_I$, we have
  \begin{equation*}
    \ket{\Phi}_{RI} = \frac1{\sqrt n}\sum_{j=1}^n\ket{\phi_j^*}_R\ket{\phi_j}_I,
  \end{equation*}
  where complex conjugation is taken in the known basis $\{\ket{i}, i\in [n]\}$.
\end{lemma}
\begin{proof}
Let $U$ be a unitary operator such that $U\ket j=\ket{\phi_j}$ for every $j\in [n]$. Then
\[
  \frac1{\sqrt n}\sum_{j=1}^n\ket{\phi_j^*}\ket{\phi_j}
  =
  (U^*\otimes U)\ket{\Phi_n}
  =
  (I\otimes U)(U^*\otimes I)\ket{\Phi_n}.
\]
By the transpose trick (see for example~\cite[Exercise 3.7.12]{Wilde2013}), we have
$(U^*\otimes I)\ket{\Phi_n}=(I\otimes U^\dagger)\ket{\Phi_n}$, and hence
\[
  (I\otimes U)(U^*\otimes I)\ket{\Phi_n}
  =
  (I\otimes UU^\dagger)\ket{\Phi_n}
  =
  \ket{\Phi_n}.
\]
\end{proof}

We keep the reference register $R$ throughout the algorithm and measure it at the end.

Next, we show how to implement a Grover-type iterate that preserves each hidden branch $\ket{\phi_j}_I\ket{\mathrm{arm}_j}_A$ while amplifying the amplitude of the best arm. 
The following lemma shows that $Q$ in \eqref{eq:branch preserving Grover} preserves each hidden branch and acts as a rotation in each branch sub-space. 

\begin{lemma}[Hidden-branch Grover rotation]
\label{lem:hidden-grover-rotation}
For a given \HidQMAB{} environment $\cE$, let $\cH_j$ be the two-dimensional subspace spanned by $\{\ket{\phi_j} \otimes \Pi\ket{\mathrm{arm}_j}, \ket{\phi_j}\otimes (I-\Pi)\ket{\mathrm{arm}_j}\}$ or the one-dimensional span of $\cE\ket{\phi_j,0}$ if $p_j\in\{0,1\}$.  Then $\cH_j$ is invariant under $Q$. Moreover, for $0<p_j<1$, in the ordered basis $(\ket{g_j}, \ket{b_j})$, $Q\big|_{\cH_j}$ is a rotation by angle $2\theta_j$, where $\theta_j:=\arcsin(\sqrt{p_j})$.
\end{lemma}

\begin{proof}
  Define $\ket{g_j} :=
  \ket{\phi_j}
  \frac{\Pi\ket{\mathrm{arm}_j}}{\sqrt{p_j}},$ and $\ket{b_j}
  :=
  \ket{\phi_j}
  \frac{(I-\Pi)\ket{\mathrm{arm}_j}}{\sqrt{1-p_j}}.
$
Let
\[
  \ket{u_j}
  :=
  \cE\ket{\phi_j,0}
  =
  \sin\theta_j\ket{g_j}
  +
  \cos\theta_j\ket{b_j}.
\]
The reflection $S_\Pi:=I_{IA}-2(I_I\otimes\Pi_A)$ preserves $\cH_j$ because it acts trivially on $I$ register and acts as $\diag(-1,1)$ in the displayed basis.  Let $S_0:=I_{IA}-2(I_I\otimes\ket{0}\!\bra{0}_A)$. The other reflection in $Q$ is $\cE S_0\cE^\dagger$. Since $\cE\ket{\phi_k}_I\ket{0}_A=\ket{u_k}$, we have $\cE S_0\cE^\dagger=I_{IA}-2\sum_k\ket{u_k}\!\bra{u_k}$. The subspaces $\mathcal H_k$ are mutually orthogonal, and $\ket{u_k}\in\mathcal H_k$. Consequently, $(\cE S_0\cE^\dagger)|_{\mathcal H_j}=I_{\mathcal H_j}-2\ket{u_j}\!\bra{u_j}$, so $\cE S_0\cE^\dagger$ preserves $\mathcal H_j$.  Multiplying the two reflection matrices, including the
leading minus sign in the definition of $Q$, gives the displayed rotation.
The endpoint actions follow by applying the two reflections directly to
$\ket{u_j}$.
\end{proof}

With \cref{lem:hidden-grover-rotation} we have access to an operator $Q$ with eigenstates $\ket{v_{j,\pm}},$ where 
\(
  \ket{v_{j,\pm}}
  :=
  \frac{\ket{g_j}\pm i\ket{b_j}}{\sqrt2}.
\)
and eigenphases
\(
  \varphi_{j,+}=\frac{\theta_j}{\pi},
  \varphi_{j,-}=1-\frac{\theta_j}{\pi}.
\)
Then $Q$ is used to perform a threshold test for each branch. 

\begin{lemma}[Threshold test for a single branch]
\label{lem:threshold-test-single-branch}
Consider a \HidQMAB{} environment $\cE$ as in \cref{def:hidqmab} with the branch subspaces $\cH_j$ as in \cref{lem:hidden-grover-rotation}.  Fix a threshold
$\tau\in[0,1]$, a gap $\eta\in(0,1/2)$, and an
amplitude error $a\in(0,1/4)$.  There is a unitary $\GTT(\eta,a;\tau)$ acting on the selector register $I$, the arm register $A$, and auxiliary registers $C$ and $P$, which can be
constructed using
\[
  O\!\left(\frac1\eta\log\frac1a\right)
\]
queries to $\cE$ and $\cE^\dagger$ such that: (i) every subspace $\cH_j\otimes\cH_{CP}$ is invariant; (ii) for every $\ket{\psi_j}_{IA}\in\cH_j$,
\begin{align*}
  p_j\ge\tau+\eta
  &\Longrightarrow
  \norm{
    \bigl(I_{IAP}\otimes\bra{1}_C\bigr)
    \GTT(\eta,a;\tau)
    \bigl(\ket{\psi_j}_{IA}\ket{0}_{CP}\bigr)
  }
  \le a,
  \\
  p_j\le\tau-\eta
  &\Longrightarrow
  \norm{
    \bigl(I_{IAP}\otimes\bra{0}_C\bigr)
    \GTT(\eta,a; \tau)
    \bigl(\ket{\psi_j}_{IA}\ket{0}_{CP}\bigr)
  }
  \le a.
\end{align*}

Here $C=0$ denotes the high-reward outcome.

\end{lemma}

\begin{proof}[Proof sketch]
  Note that both phases encode the same reward, as $\sin^2(\pi\varphi_{j,\pm})=p_j$. Hence, we can use  \ac{QPE} (see \cref{lem:QPE}) on $Q$ together with a threshold comparison to implement a branch-preserving threshold test.  
The proof follows from standard techniques of phase estimation followed by a reversible comparison and uncomputation (see for example \cite[Lemma 22]{Childs2017}).  
Let $
  \alpha_\tau:=\frac1\pi\arcsin\sqrt\tau
$, and
run QPE on $Q$ and classify an estimated phase as high precisely when it lies
in the symmetric interval
$
  [\alpha_\tau,1-\alpha_\tau].
$
Copy the comparison to $C$, then apply the inverse comparison
and inverse QPE to the phase register, retaining any residual
workspace. For a promised eigenphase, the wrong-flag norm is
the square root of its QPE misclassification probability:
inverse QPE is unitary. Exact reset of the phase workspace
is neither claimed nor needed. Both eigenphases in a branch
have the same ideal classification.

It remains to choose the QPE precision.  The function
$
  f(p):=\frac1\pi\arcsin\sqrt p
$
satisfies
\[
  f'(p)=\frac{1}{2\pi\sqrt{p(1-p)}}\ge\frac1\pi
  \qquad (0<p<1).
\]
Consequently, if $|p_j-\tau|\ge\eta$, then each relevant eigenphase is at
distance at least $\eta/\pi$ from the nearest endpoint of the comparison
interval.  Taking $N_t=\Theta(1/\eta)$ in
\cref{lem:QPE} makes one QPE comparison correct with a fixed
probability strictly larger than $1/2$.  Repeating it coherently
$O(\log(1/a))$ times and taking the reversible majority reduces the
wrong-classification probability to at most $a^2$.

Every controlled power of $Q$ preserves $\cH_j$, and all remaining QPE,
comparison, and majority gates act only on workspace registers.  Hence the
entire construction preserves $\cH_j\otimes\cH_{CP}$.  In the eigenbasis
$\{\ket{v_{j,+}},\ket{v_{j,-}}\}$, the squared norm of the wrong-flag
component of an arbitrary normalized state in $\cH_j$ is a convex
combination of the two eigenphase error probabilities, and is therefore at
most $a^2$.  Taking square roots gives the two claimed amplitude bounds.
The same argument holds with spectators because the construction acts as the
identity on them.  The endpoint cases $p_j\in\{0,1\}$ follow from the phases
$0$ and $1/2$, respectively.

One implementation of controlled $Q$ uses one controlled query each to $\cE$ and $\cE^\dagger$; the leading minus sign in $Q$ must also be controlled, implemented by a $Z$ gate on the QPE control.  A QPE run of precision $N_t^{-1}=\Theta(\eta)$
therefore uses $O(1/\eta)$ environment queries, giving the stated total
query complexity after majority repetition.
\end{proof}

\cref{lem:threshold-test-single-branch} and \cref{lem:uniform-eigenbasis} together allow us to solve  \cref{def:Q BAI} by modifying \cite{WYLC21} algorithm. We briefly summarize our approach.  Stemming from standard \ac{MAB} techniques (successive cancellation as in \cite{EvenDar2002}), the idea is to find $\ell_1, \ell_2\in [0,1], \ell_1>\ell_2$ so that only the best arm (or the best two arms) belong to $[\ell_2, \ell_1]$. This can be done via iterative shrinking of an initial interval $[0,1]$.

For that we need to be able to flag arms with respect to their location compared to $\ell_1, \ell_2$. First, we develop a variable-time version of the threshold test  \GTT~using \cite{Ambainis2012,WYLC21}'s work (see \cref{thm:vtaa-vtae}). 
The idea is to apply \GTT~for  $m:=\Theta(\log 1/\Delta)$ times, where $\Delta=\ell_1-\ell_2$.  We have auxiliary registers $(C_r,P_r), r\in [m]$ and $F$. 
At each iteration $r$, conditioned on $C_1=\cdots=C_{r-1}=0$, we apply $\GTT$ with precision $2^{-r}$ to $I, A$ and registers $(C_r, P_r)$. The resulting algorithm is denoted by {\tt VGTT} and \cref{alg:variable-time-GTT} in \cref{app:vt-gtt} with the initial state $\ket{\Phi}_{RI}$.
 Then, we have the following lemma with the proof in \cref{app:VGTT-details}.

\begin{lemma}[Variable-time threshold test]\label{lem:vt threshold test}
  {\tt VGTT} applied to register $I$ of $\ket{\Phi}_{RI}$~outputs a state such that condition on branch $j$, if $p_j \ge \ell_1 - \Delta/8$, the amplitude of $\ket{1}_F$ is at least $\sqrt{1 - m a^2}$, and if $p_j \le \ell_1 - \Delta/2$, the amplitude of $\ket{0}_F$ is at least $\sqrt{1 - a^2}$. 
\end{lemma}

Then, the amplitude of $\ket1_F$ is used to find how many branches are in $p_j\ge \ell_1-\Delta/8$ region.

\subsection{Locating the Spectral Gap}
 \label{sec:locate}
We locate the two largest rewards by successively shrinking intervals. The construction of~\cite[Lemma~5]{WYLC21} uses an artificial arm of reward one. The same analysis and construction can be applied in the hidden-basis setting as well. Hence, we omit the details.
\begin{lemma}[cf.~ Lemma 5 in \cite{WYLC21}]
\label{lem:spec-shrink}
Fix $k\in\{1,2\}$ and an interval $I \subseteq[0,1]$ of width $w$. There is an algorithm $\SpecShrink(\cE,k,I,\delta)$ that when $p_k\in I$ returns an interval $J\subseteq[0,1]$ such that $
  |J|=\frac35 w $
and
$
  \Pr[p_k\in J]\ge1-\delta.
$
For an arbitrary $\cE$, the query complexity is
\begin{equation*}
  O\!\left(
    \frac{\sqrt n}{w}
    \polylog\!\left(\frac{n}{\delta w}\right)
  \right).
\end{equation*}
If the best arm is unique and $w\ge \Delta_{\mathrm{arm}}/8$, then expected query complexity is
\begin{equation*}
  O\!\left(
    \sqrt{\Gamma}\,
    \polylog\!\left(\frac{n}{\delta\Delta_{\mathrm{arm}}}\right)
  \right),
\end{equation*}
where $\Gamma =\sum_{j\ne j^\star}\frac{1}{(p_\star-p_j)^2}$. 
\end{lemma}
\begin{proof}[Proof sketch]
The proof is similar to that of \cite[Lemma~5]{WYLC21}, but by taking into account the  fact that the artificial arm is appended as a separate, known arm and all operations are implemented in the hidden basis using branch-preserving operations. Full details are given in \cref{app:proof:spec-shrink}.
\end{proof}

Using $\SpecShrink$, we present $\SpecLocate$ to locate the spectral gap between the two largest $p_j$. Compared to its counterpart in \cite{WYLC21}, $\SpecLocate$ is modified to ensure almost sure termination in finite time. Therefore, we have the following result with the proof in \cref{app:proof:spec-locate}.

\begin{algorithm}[t]
\caption{$\SpecLocate(\cE,\delta)$}
\label{alg:spec-locate}
\begin{algorithmic}[1]
\For{$s=1,2,\ldots$} 
  \State $\beta_s\gets\delta/(64n8^s)$
  \State $I_1,I_2\gets[0,1]$
  \For{$q=1,\ldots,s$}
    \State $I_1\gets\SpecShrink(\cE,1,I_1,\beta_s/(2s))$\Comment{See \cref{lem:spec-shrink}}
    \State $I_2\gets\SpecShrink(\cE,2,I_2,\beta_s/(2s))$
    \If{$\min I_1-\max I_2\ge2|I_1|$}\label{line:if speclocate}
      \State $\mu\gets(\min I_1+\max I_2)/2$ and 
       $\Delta\gets\min I_1-\max I_2$
      \State \Return $(I_1,I_2,\mu,\Delta)$
    \EndIf
  \EndFor
\EndFor
\end{algorithmic}
\end{algorithm}

\begin{theorem}
\label{thm:spec-locate}
Given a \HidQMAB{} environment $\cE$ with unique best arm.  
$\SpecLocate(\cE,\delta)$ terminates almost surely and with probability at least
$1-\delta$, returns $\mu  \in (0,1)$ and $\Delta \ge \tfrac{3}{10}\Delta_{\mathrm{arm}}$ such that 
\begin{equation}
    \label{eq:best-arm-location}
   \forall j\ne j^\star: \qquad   p_j  \le   \mu-\Delta/2 <  \mu+\Delta/2 \le  p_\star 
\end{equation}
Furthermore, the expected query complexity is 
\begin{equation*}
  O\!\left(
    \sqrt{\Gamma}\,
    \polylog\!\left(\frac{n}{\delta\Delta_{\mathrm{arm}}}\right)
  \right).
\end{equation*}
\end{theorem}

This result implies that  $\SpecLocate$ can be used to find a lower bound on the spectral gap of a Hamiltonian and also to locate it. The mentioned existing algorithms for ground state preparation assume knowledge of the spectral gap, so this corollary provides a way to obtain such information efficiently.
\begin{corollary}[Hamiltonian spectral gap location]
  There is a quantum algorithm that, given controlled access to $W_H, W_H^\dagger$ for a Hamiltonian $H$ with non-zero spectral gap $\Dgs$  outputs $\mu_E\in [-\alpha,\alpha]$ and $\Delta_E \in [\frac{3}{10\sqrt2}\Dgs, \Dgs]$ so that $E_0\le \mu_E-\Delta_E/2\le \mu_E+\Delta_E/2\le E_1$, with  probability at least $1-\delta$ using $\tO\!\left(\frac{\alpha}{\Dgs}\sqrt{\deff}\right)$ expected  queries.
\end{corollary}
\begin{proof}[Proof sketch]
  This result follows  from \cref{thm:spec-locate} and \cref{lem:Hamiltonian to QMAB}. Let $r_+=\min I_1$ and $r_-=\max I_2$, and set
$
f(p)=\frac{8\alpha}{\pi}
     \left(\arccos\sqrt p-\frac{\pi}{4}\right)
$, reversing the mapping from reward to energy.
Output $e_-=f(r_+)$, $e_+=f(r_-)$,
$\mu_E=(e_-+e_+)/2$, and $\Delta_E\ge(\alpha/C)(r_+-r_-)\ge(3c/(10C))\Delta_{\rm gs}=3\Delta_{\rm gs}/(10\sqrt2)$. 
The interval for $\Delta_E$ and query complexity follow from direct calculations. 
\end{proof}

\subsection{Finding the Best Arm}
Having located the spectral gap and \cref{thm:spec-locate}, the best arm (ground state) can be efficiently prepared using spectral amplification.
\begin{theorem}\label{thm:QBAI}
  For any environment $\cE$, as in \cref{def:hidqmab}, with $n$ arms and non-zero  $\Delta_{\mathrm{arm}}>0$, there exists a quantum algorithm that, given controlled access to $\cE$ and $\cE^\dagger$, solves the best arm identification in \cref{def:Q BAI} using $O(\sqrt{\Gamma}\,\polylog(n/(\delta\epsilon \Delta_{\mathrm{arm}})))$ expected queries.
\end{theorem}
\begin{proof}[Proof sketch]
The argument is similar to the proof of~\cite[Theorem 4]{WYLC21}. Per~\cref{thm:spec-locate}, running $\SpecLocate(\cE, \delta/2)$ locates a gap between the best arm and the rest as in~\cref{eq:best-arm-location}. Condition on its correct output, set $\ell_1 = \min I_1$ and $\ell_2 = \max I_2$. Then $p_\star \ge \ell_1 \ge \ell_1 - \Delta/8$, while all other arms obey $p_j \le \ell_2 < \ell_1 - \Delta/2$. Running \texttt{VGTT}
 with appropriately chosen $a=O(\sqrt{\frac{\eps}{n}})$
 only accepts the best arm and rejects all other arms with high probability, and amplifying its $F=1$ component gives the best arm state. The quantitative error and stopping-time analysis, including why tracing out the reference leaves the best-arm state, are given in \cref{app:proof-hidden-best}.

\end{proof}
As a result we obtain ground state preparation as a corollary of the best arm identification algorithm:
\begin{corollary}
  For any Hamiltonian $H$ with non-zero spectral gap $\Dgs$, there exists a quantum algorithm that, given controlled access to $W_H$ and $W_H^\dagger$, outputs a state $\rho$ satisfying $\langle\phi_0|\rho|\phi_0\rangle\geq 1-\epsilon$ with probability at least $1-\delta$ using $\tilde O\!\left(\frac{\alpha}{\Dgs}\sqrt{\deff}\right)$ queries.
\end{corollary}

\paragraph{PAC formulation of QMAB.}
Next, we address the non-unique case, where $\Delta_{\mathrm{arm}}=0$ and hence \cref{thm:QBAI} does not directly apply.
For that instead of asking to prepare a state close to the best arm (ground state), the objective is to prepare a state with reward (energy) close to the best reward (ground energy). More precisely we have the following formulation:
\begin{problem}[PAC for QMAB]\label{def:PAC}
  Given $\epsilon, \delta>0$, and controlled access to a \HidQMAB~environment $\cE$ as in \cref{def:hidqmab}, and its inverse $\cE^\dagger$, with probability at least $1-\delta$, output a state $\rho_{I}$ on the input register $I$ such that $\rew(\rho):= \tr\qty\big((I\otimes \Pi) \cE(\rho_I\otimes \ketbra{0})\cE^\dagger)\ge \max_j p_j - \epsilon$.  
\end{problem}
Then, the PAC learner of \cite[Corollary 1]{WYLC21} can be modified to solve the PAC problem in the hidden basis setting as well.  Formally, we have the following corollary with the proof given for completeness and referred to \cref{sec:proof:cor:PAC}.
\begin{corollary}\label{cor:PAC}
  Given, $\epsilon, \delta\in (0, 1/3)$, for any environment $\cE$, as in \cref{def:hidqmab}, with $n$ arms and possibly degenerate rewards, there exists a quantum algorithm that, given controlled access to $\cE$ and $\cE^\dagger$, solves  \cref{def:PAC} using $O(\sqrt{n}/\epsilon\,\polylog(n/(\delta\epsilon)))$ expected  queries.
\end{corollary}

\subsection{Lower Bounds}
The oracle QMAB is a special case of \cref{def:hidqmab} and  its lower bound can be transferred to \HidQMAB{}.  
\begin{corollary}[cf. Theorem 5 in \cite{WYLC21}]
\label{thm:lower-exact}
For every $n\ge2$ and every $
  0<p_2\le p_3\le\cdots\le p_n\le1,
$
there is a family of \HidQMAB~environments  such that every member has
\begin{equation*}
  \Gamma
  =
  \Theta\!\left(
    \sum_{j=2}^n\frac1{p_j^2}
  \right),
\end{equation*}
and any quantum algorithm that prepares the unique best-arm state to a fixed constant trace-distance error with success probability at least $2/3$ requires
$
  \Omega(\sqrt{\Gamma})
$
controlled queries in the worst case over the family.
\end{corollary}

The above lower bound does not directly apply to ground state preparation, as \HidQMAB{} is a specific way of encoding Hamiltonian into a hidden-basis environment. We address this by proving a separate lower bound for fixed-spectrum ground-state preparation.

{
  \begin{theorem}[Hamiltonian ground-state lower bound]
\label{thm:phase-ground-lower-main}
For every $n\ge2$, $\alpha>0, \Dgs\in (0,2\alpha]$,  and
$k\in\{2,\ldots,n\}$, there is a family of Hamiltonians with  norm $\le \alpha$,with spectral gap $\Dgs$, and
$$
d_{\mathrm{eff}}
=(k-1)+(n-k)\left(\frac{\Dgs}{2\alpha}\right)^2,
$$
such that preparing their ground states to fidelity at least
$9/10$, with probability at least $2/3$, requires
$\Omega((\alpha/\Dgs)\sqrt{d_{\mathrm{eff}}})$ queries in the worst case.
It also holds for worst-case expected query complexity.
\end{theorem}

\begin{proof}
  We construct two families of Hamiltonians. 
 For the first family, fix
$S\subseteq[n]$ with $|S|=k$ and, for $x\in S$, set
$$
H_x^{(1)}
=-\alpha\ketbra{x}
+(-\alpha+\Dgs)\sum_{j\in S\setminus\{x\}}\ketbra{j}
+\alpha\sum_{j\notin S}\ketbra{j}.
$$
Every $H^{(1)}_x$ has the same spectrum, unique ground state $\ket x$, gap $\Dgs$, and norm at most $\alpha$ and 
   \begin{equation}\label{eq:eff-dim-lower bound proof}
    \Ggs = \frac{k-1}{\Dgs^2}+\frac{(n-k)}{4\alpha^2}, \qquad \deff = (k-1)+(n-k)(\Dgs/(2\alpha))^2.
   \end{equation}
Let $H^{(1)}_{\rm ref}=(-\alpha+\Dgs)\sum_{j\in S}\ketbra j+\alpha\sum_{j\notin S}\ketbra j$, used as a reference Hamiltonian for comparison. With $\tau=\pi/(4\alpha)$, the evolution unitary $e^{i\tau H^{(1)}_x}$  of each $H^{(1)}_x$ satisfies
\begin{equation}\label{eq:W_h diff}
  \norm{e^{i\tau H^{(1)}_x}-e^{i\tau H^{(1)}_{\rm ref}}} =\norm{(1-e^{i\tau \Dgs})\ketbra{x}}
=|1-e^{i\tau\Dgs}|\le\frac{\pi\Dgs}{4\alpha},
\end{equation}
this is because the difference between the evolution unitaries is only on the state $\ket{x}$ and has magnitude at most $|1-e^{i\tau\Dgs}|$.

If an algorithm can  prepare the ground state of $H^{(1)}_x$ with high fidelity, it  must be able to distinguish $H^{(1)}_x$ from $H^{(1)}_{\rm ref}$ and can output $x$ with a constant probability.
Suppose the algorithm uses $T$ controlled phase-oracle queries. Then we can write pure states $\ket{\Psi_t^x}$ and $\ket{\Psi_t^{\rm ref}}$ for the states after $t$ queries to the controlled phase oracle for $H^{(1)}_x$ and $H^{(1)}_{\rm ref}$, respectively. This can be done by purifying the algorithm's internal state and the query register. Let $O_x$ and $O_{\rm ref}$ denote the corresponding controlled phase oracles and $V_t$ the algorithm's oracle-independent unitary between the $t$-th and $(t+1)$-th queries. Let $\Pi_x=\ketbra{x}\otimes I$ on the queried Hamiltonian register and all other registers.
Then
\begin{align*}
\ket{\Psi_{t+1}^x} = V_t O_x \ket{\Psi_t^x},\qquad 
\ket{\Psi_{t+1}^{\rm ref}} = V_t O_{\rm ref} \ket{\Psi_t^{\rm ref}}.
\end{align*}
As a result,
\begin{align*}
  \ket{\Psi_{t+1}^x} - \ket{\Psi_{t+1}^{\rm ref}} 
  = V_t O_x  (\ket{\Psi_t^x} - \ket{\Psi_t^{\rm ref}}) +V_t(O_x - O_{\rm ref})\ket{\Psi_t^{\rm ref}}.
\end{align*}
As a result, taking norms and using the triangle inequality gives
\begin{align*}
  \norm{\ket{\Psi_{t+1}^x} - \ket{\Psi_{t+1}^{\rm ref}}} 
  &\le \norm{\ket{\Psi_t^x} - \ket{\Psi_t^{\rm ref}}} + \norm{(O_x - O_{\rm ref})\ket{\Psi_t^{\rm ref}}}\\
  &\le  \norm{\ket{\Psi_t^x} - \ket{\Psi_t^{\rm ref}}} + \frac{\pi\Dgs}{4\alpha} \norm{\Pi_x \ket{\Psi_t^{\rm ref}}},
\end{align*}
where for the last inequality we used the fact that the oracle difference is supported only on $\ket x$, together with the bound $\frac{\pi\Dgs}{4\alpha}$ in \eqref{eq:W_h diff}.
Summing over $x\in S$ and recursively applying the inequality on $T$ queries gives
\begin{align}\label{eq:sum norm dist lower bound proof}
  \left(\sum_{x\in S}\norm{\ket{\Psi_{T}^x}-\ket{\Psi_{T}^{\rm ref}}}^2\right)^{1/2}
\le\frac{\pi\Dgs}{4\alpha}T,
\end{align}
where the last inequality used the fact that the projectors $\Pi_x$, $x\in S$, are orthogonal and the initial states $\ket{\Psi_0^x}$ and $\ket{\Psi_0^{\rm ref}}$ are identical.

Let $q_x$ be the probability that measuring the output on
input $H_x$ returns $x$. The assumed fidelity and success
guarantees imply $q_x\ge(2/3)(9/10)=3/5$. Also let $q_x^{\rm ref}$ be the probability sampling the outcome $x$ when using the reference oracle in the algorithm.   Since,  the trace distance is an upper bound on the probability of distinguishing the final states, one has
\[
|q_x - q_x^{\rm ref}| \le \norm{\ket{\Psi_T^x}-\ket{\Psi_T^{\rm ref}}}.
\]
Average over $x\in S$, using \eqref{eq:sum norm dist lower bound proof} and the concavity of the square root gives
\[
\left(\frac{1}{k}\sum_{x\in S} \norm{\ket{\Psi_T^x}-\ket{\Psi_T^{\rm ref}}}^2\right)^{1/2} \le   \frac{\pi\Dgs}{4\alpha}\frac{T}{\sqrt{k}}.
\] 
Note that $q_x\ge 3/5$, and under the reference
oracle, the corresponding probabilities satisfy
$\sum_{x\in \cS}q_x^{\mathrm{ref}}\le1$. Hence the left hand side is larger than 
\[
\frac{1}{k}\sum_{x\in S}|q_x - q_x^{\rm ref}| \ge \frac{1}{k}\sum_{x\in S}\left(q_x - q_x^{\rm ref}\right) \ge \frac{3}{5} - \frac{1}{k}
\]
Thus, when $k\ge 2$, one has $ \frac{\pi\Dgs}{4\alpha}\frac{T}{\sqrt{k}} \ge \frac{3}{5} - \frac{1}{k} \ge \frac{1}{10}$. Hence, $T=\Omega(\alpha \sqrt{k}/\Dgs)$ for $k\ge 2$.

For the second family, fix $\cS^\bot\subseteq[n]$ with $|\cS^\bot|=k-1$, and let $F:=[n]\setminus \cS^\bot$ be the candidate set. Then for $y\in F$, set
$$
H_y^{(2)}=
-\alpha\ketbra{y}
+(-\alpha+\Dgs)\sum_{j\in \cS^\bot}\ketbra{j}
+\alpha\sum_{j\notin \cS^\bot\cup\{y\}}\ketbra{j}.
$$
Similarly, the reference Hamiltonian is
$
H^{(2)}_{\rm ref}=(-\alpha+\Dgs)\sum_{j\in \cS^\bot}\ketbra{j}+\alpha\sum_{j\notin \cS^\bot}\ketbra{j}.
$

In this case, for $\tau =\pi/4\alpha$, the difference between the evolution unitaries of $H_y^{(2)}$ and $H^{(2)}_{\rm ref}$ is
supported only on $\ket{y}$ and
\begin{equation}\label{eq:W_h diff 2}
  \norm{e^{i\tau H^{(2)}_y}-e^{i\tau H^{(2)}_{\rm ref}}} =\norm{(1-e^{i\tau 2\alpha})\ketbra{y}}
=|1-e^{i\pi/2}|\le\sqrt2.
\end{equation}
Using the same argument as for the first family, we have 
$$
\frac{\sqrt2 T}{\sqrt{|F|}}
\ge\frac1{|F|}\sum_{y\in F}|q_y-q_y^{\mathrm{ref}}|
\ge\frac35-\frac1{|F|}\ge\frac1{10},
$$
where the last inequality uses $|F|\ge 2$. Note that $|F|=n-k+1$. Hence, 
when $|F|\ge 2$, we have $T = \Omega(\sqrt{|F|}) = \Omega(\sqrt{n-k+1})$. When $|F|=1$, the first family already gives the required bound.  Note that the two families have the same spectrum. Therefore, taking the union of the two families gives the claimed lower bound:
$$
T=\Omega\!\left(
\max\left\{\frac{\alpha\sqrt{k}}{\Dgs},
                 \sqrt{n-k+1}\right\}\right)
=\Omega\!\left(
\frac{\alpha}{\Dgs}\sqrt{d_{\mathrm{eff}}}\right).
$$
For an algorithm with worst-case expected count $T$, truncate
after $40T$ queries. Markov's inequality reduces each $q_x$
by at most $1/40$, leaving a positive constant margin in the
bound above and proving the expected-query assertion.
\end{proof}
}

We now turn to the PAC lower bound and prove the following result:
\begin{corollary}[PAC lower bound]
\label{thm:lower-pac}
For every $n\ge4$ and $\eps\in(0,1/8)$, any quantum algorithm that solves \cref{def:PAC} with constant success probability 
requires
$
  \Omega\!\left(\frac{\sqrt n}{\eps}\right)
$
 queries.
\end{corollary}
\begin{proof}
 For each $x\in[n]$, define $\cE_x$ as the environment such that $\cE \ket{y}\ket{0}=\ket{y}\ket{\mathrm{arm}_y}$, where 
  $$\ket{\mathrm{arm}_y}=\sqrt{\frac{1}{2}+2\eps\mathbf{1}_{\{y=x\}}}\ket{1}+\sqrt{\frac{1}{2}-2\eps\mathbf{1}_{\{y=x\}}}\ket{0},\qquad \forall y\in[n].$$
Set $\Pi = \ketbra{1}$.
If an output state $\rho_x$ is $\eps$-optimal, then
\begin{equation*}
  \rew(\rho_x) = \frac12+2\eps\bra x\rho_x\ket x
  \ge
  \frac12+\eps,
\end{equation*}
hence $\bra x\rho_x\ket x\ge\frac12.$
 Measuring in the computational basis therefore identifies $x$ with constant probability. Hence, any  PAC algorithm that outputs an $\eps$-optimal arm must also identify the best arm with constant probability. The lower bound then follows from a similar proof as in \cref{thm:lower-exact}.
 Take each arm block of $\mathcal E_x$ to be the real two-dimensional rotation by $\theta_y=\arcsin\sqrt{1/2+2\epsilon\mathbf1_{\{y=x\}}}$, taking $|0\rangle$ to the displayed arm state. Use the rotation by $\pi/4$ on every arm in the reference oracle. The oracle difference is supported on selector $x$ and has norm at most $4\epsilon/\sqrt3$ because $1/2+2\epsilon\le3/4$. An $\epsilon$-optimal output has weight at least $1/2$ on $x$, so the unconditional probability of identifying $x$ is at least $1/3$. The  calculation above gives
 $$
 \frac13-\frac1n\le\frac{4\epsilon T}{\sqrt{3n}}.
 $$
 For $n\ge4$ the left side is at least $1/12$, proving the claim.

\end{proof}

Therefore, we can obtain the following PAC Hamiltonian lower bound:
\begin{corollary}[PAC Hamiltonian lower bound]
\label{thm:phase-pac-lower-main}
For $n\ge4$, $\alpha>0$ and $0<\eps<\alpha/4$, preparing, with probability at least $2/3$, a state whose expected energy is at most $E_0+\eps$ for every $n$-dimensional $H$ with $\norm{H}\le\alpha$ requires $\Omega(\alpha\sqrt n/\eps)$ controlled queries to $W_H$ and its inverse.
\end{corollary}
\begin{proof}
For an unknown $x\in[n]$, set $H_x=2\eps(I-\ketbra x)$ and compare it to $H_{\rm ref}=2\eps I$. We have $\norm{H_x}=2\eps\le\alpha$, with $E_0=0$ and
$$\norm{e^{i\tau H_x}-e^{i\tau H_{\rm ref}}}
=|1-e^{2i\tau\eps}|\le\frac{\pi\eps}{2\alpha}.$$
Whenever a state $\rho_x$ has expected energy at most $\eps$, the identity $\tr(H_x\rho_x)=2\eps(1-\bra x\rho_x\ket x)$ gives $\bra x\rho_x\ket x\ge1/2$. A classical success probability of $2/3$ implies that measuring the unconditional output returns $x$ with probability at least $q=1/3>1/n$ for every $n\ge4$. Then the argument follows by the proof of \cref{thm:phase-ground-lower-main} with $k=n$ to conclude $\Omega(\alpha\sqrt n/\eps)$ queries.
\end{proof}

\section{QMAB with Initial State}\label{sec:warm}
The hidden basis quantum multi-arm bandit algorithm developed in \cref{sec:QMAB} removes  the need for   a trial state by 
starting from a maximally entangled state, and a known lower bound on the spectral gap.

It is still beneficial to study \HidQMAB~with a guided initial state. This study has at least two motivations: (i) in some applications, such a state is naturally available or can be efficiently prepared, and  it allows for potentially faster algorithms; (ii) understanding and quantifying the potential effects of a guided initial state on the algorithm's performance is important, and can be achieved by comparing our QMAB approach with existing works that assume access to such an initial state.

Through this section, we allow degenerate best arms. Let \(\Pi_\star\) be the projector onto the  subspace spanned by all the best arms: 
\[\Pi_\star := \sum_{j: p_j = p_{\star}} \ketbra{\phi_j}{\phi_j}.\]
We assume coherent access to the initial state via the unitary $U_I$ and its inverse $U_I^\dagger$, that prepares a state with best subspace overlap at least $\gamma>0$, that is
\begin{equation}\label{eq:U_I}
  U_I\ket{0} = \ket{\psi_I} = \sum_{j=1}^n c_j \ket{\phi_j}, \qquad \norm{\Pi_\star \ket{\psi_I}} \ge \gamma.
\end{equation}

While allowing for an initial state, in this section, we still remove the need for a known lower bound on the spectral gap.

\begin{problem}[Warm-start Hidden-basis QMAB]\label{def:warm}
    Given $\epsilon, \delta>0$, controlled access to a \HidQMAB{} environment $\cE$ and its inverse $\cE^\dagger$, and controlled access to a unitary $U_I$ and its inverse $U_I^\dagger$ satisfying \eqref{eq:U_I},   output a state $\rho_I$ such that $\tr(\rho_I\Pi_\star)\ge 1-\epsilon$, or in the PAC setting $\rew(\rho_I)\ge \max_j p_j - \epsilon$, with probability at least $1-\delta$. 
\end{problem}

\paragraph{Best reward estimation.} Our first step in this approach is to estimate the best reward among all arms. Lin and Tong \cite{LT20} proposed a method for estimating the ground energy with additive error $h$ and  without  a known lower bound on the spectral gap using $\tO(\frac{\alpha}{\gamma h})$ queries. We present an instance-dependent improvement of this approach. Our approach is via a variable time test that decides whether $p_\star$  exceeds a certain threshold or not. Then, a shrinking procedure, similar to the one in \cite{LT20}, iteratively refines the estimate until the desired accuracy is achieved.

\begin{definition}
\label{def:warm-truncated-location}
Given a \HidQMAB{} instance, $h>0$, and an initial state $\ket{\psi_I}$  as in \eqref{eq:U_I}, define
\begin{align}
  \mathcal L(h,\{p_j\},\ket{\psi_I})
  &:=  \sum_j
  \frac{|c_j|^2}{\max\{p_{\star}-p_j,h\}^2}
  \label{eq:warm-truncated-location}
\end{align}
\end{definition}
Note that $\mathcal L \le \frac{1}{h^2}$, since $\sum_j|c_j|^2=1$. Moreover, $\mathcal L \ge \gamma^2/h^2$ as keeping only the term for $j^*$ (or the best subspace corresponding to  $\Pi_\star$) gives a lower bound for $\mathcal L$.
\begin{theorem}[Gap-free best reward estimation]
\label{thm:warm-gap-free-location}
Given a \HidQMAB{} instance $\cE$ and $U_I$ satisfying \eqref{eq:U_I} with overlap $\gamma>0$,
for every
$h\in (0, 1/4)$ and $\delta\in(0,1/3)$, there is an algorithm that estimates $p_{\star}$ with additive error at most $h$, with probability at least $1-\delta$, and with an expected number of  
\begin{equation}
  O\!\left(\frac{1}{\gamma}
    \sqrt{\mathcal L(h,\{p_j\},\ket{\psi_I})}
    \polylog\!\left(
      \frac{1}{\delta\gamma h}
    \right)
  \right),
  \label{eq:warm-gap-free-location-cost}
\end{equation}
queries to controlled version of $\cE$ and its inverse, and 
 the same order of queries to controlled version of $U_I$ and its inverse.
Therefore, the worst-case  query complexity is
$\widetilde O(1/(\gamma h))$.
\end{theorem}
\begin{proof}
  Run the {\tt VGTT}~as in \cref{alg:variable-time-GTT} on the provided initial state,  with appropriate parameters to determine whether $p_j > \ell_1 -\frac{\Delta}{8}$ or $p_j \le \ell_1 -\frac{\Delta}{2}$. Then the amplitude of the $F$ register in the final output state after applying this procedure on the initial state can do the test on $p_\star$. 

 If $p_\star\ge \ell_1 - \Delta/8$, then the  probability (square of amplitude) for $\ket{1}_F$ in the final output state is 
  \begin{align*}
    \Pr[F=1] &= \sum_j |c_j|^2 \Pr[F=1 \mid \text{branch } j]\\
    & \ge   \sum_{j: p_j \ge \ell_1 - \Delta/8} |c_j|^2 (1 - m a^2)\\
    & \ge \gamma^2 (1 - m a^2) >   \gamma^2/2,
  \end{align*}
  where we used \cref{lem:vt threshold test} for the first inequality, and assumed $ma^2\le 1/4$ and used the overlap condition \eqref{eq:U_I}.
  Similarly, if $p_\star\le \ell_1 - \Delta/2$, then all branches have $p_j \le \ell_1 - \Delta/2$, and the probability (square of amplitude) for $\ket{1}_F$ in the final output state is
  \begin{align*}
    \Pr[F=1] & \le   \sum_{j} |c_j|^2 a^2\le a^2,
  \end{align*}
  {where we used \cref{lem:vt threshold test}. Set
  $a_{\rm hi}:=\gamma^2/2$ and $b_{\rm lo}:=2a^2$.
  Choose $ma^2\le1/4$ and $a\le\gamma/4$.
  In the high case,
  $p_{\mathrm{succ}}\ge3\gamma^2/4>a_{\rm hi}$;
  in the low case,
  $p_{\mathrm{succ}}\le a^2<b_{\rm lo}$.
  Moreover, $a_{\rm hi}-b_{\rm lo}\ge3\gamma^2/8$.
  Thus \cref{cor:variable-time-promise-test} applies with
  thresholds $(a_{\rm hi},b_{\rm lo})$, per-test failure
  budget $\xi$, and internal-estimation budget at most
  $\xi/4$. On accurate internal estimates its query cost is
  \begin{equation}\label{eq:query for test when aplified}
    \widetilde O\!\left(
       \left[t_{\max}+\frac{t_{\mathrm{avg}}}{\gamma}\right]
       \log\frac1\xi
    \right).
  \end{equation}
  Its deterministic cap is
  $\widetilde O(t_{\max}/\gamma)$ even when neither
  promise holds.}
From  \cref{lem:hidden-stopping}, $t_{\mathrm{max}} = O\!\left(\frac{1}{\Delta}\log\frac1a\right)$ and 
  \begin{equation}\label{eq:t_ave^2 test vtt}
  t_{\mathrm{avg}}^2   =  O\!\left[
    \left(
      \frac{\sum_{i: p_i \ge \ell_1-\Delta/2} |c_i|^2}{\Delta^2}
      +
      \sum_{i: p_i < \ell_1-\Delta/2}
      \frac{|c_i|^2}{(\ell_1-p_i)^2}
    \right)
    \log^2\frac1a
  \right].
\end{equation}

We now shrink an interval containing $p_{\star}$.  Suppose $I=[a,b]$  of width $w$ contains $p_{\star}$.
Let
\begin{equation}
  x_s:=a+\frac{s w}{5}
  \qquad(s=0,\ldots,5).
\end{equation}
For $s=1,2$, we run the above test with
$(\ell_2,\ell_1)=(x_s,x_{s+2})$ and denote its bit by $B_s$. Noting that $\Delta =\frac{2}{5}w$, conditioned on correct
promised tests,
\begin{equation}
  B_s=0\Longrightarrow p_{\star}<x_{s+2}-w/20<x_{s+2},
  \qquad
  B_s=1\Longrightarrow p_{\star}>x_{s+1}>x_{s}.
  \label{eq:weighted-location-implications}
\end{equation}
Return
\begin{equation}
  \begin{cases}
    [x_0,x_3], & (B_1,B_2)=(0,0),\\
    [x_2,x_5], & (B_1,B_2)=(1,1),\\
    [x_1,x_4], & \text{otherwise}.
  \end{cases}
  \label{eq:weighted-location-shrink}
\end{equation}
Every returned interval has width $3w/5$, and
\cref{eq:weighted-location-implications} shows that it contains $p_{\star}$. The combination $(0,1)$ is impossible on the correct-test event: $B_1=0$ implies $p_\star<x_3$, whereas $B_2=1$ implies $p_\star>x_3$.

Start from $[0,1]$ and repeat the contraction until the returned width is at
most $h$. The midpoint of this interval then satisfies
\begin{equation}
  \left|\text{midpoint}-p_{\star}\right|\le \frac{h}{2}.
\end{equation}

It remains to analyze the query complexity of this contraction procedure at any interval width $w\ge h$. We give a uniform bound on $t_{\mathrm{avg}}$ in \eqref{eq:t_ave^2 test vtt}.

At any run of the test, given past successful runs, $p_{\star}\in [a,b]$. Then for any sub-interval $[\ell_2, \ell_1]$ in the shrinking stage we have $\Delta = \ell_1 - \ell_2 = 2w/5$. 

We show that the contribution of each branch to the sum in \eqref{eq:t_ave^2 test vtt} is uniformly bounded by
\begin{equation}\label{eq:branch contribution in t_ave}
  O\qty(\frac{|c_j|^2}{(\max\{p_{\star}-p_j, h\})^2}),
\end{equation}
up to a constant factor.

If $p_{\star}\ge \ell_1-\Delta/8$, then for any branch $j$ with $p_j\le \ell_1-\Delta/2$, we have 
\begin{equation}
  p_{\star}-p_j
  =
  (p_{\star}-\ell_1)+(\ell_1-p_j)
  \le
  6(\ell_1-p_j),
\end{equation}
where we used $p_{\star}-\ell_1\le w$ and
$\ell_1-p_j\ge \Delta/2 =w/5$. On the other hand, $p_{\star}-p_j \ge 3\Delta/8=3w/20$. Hence, $\ell_1-p_j \ge \tfrac{1}{40}\max\{\pstar-p_j, h\}$, and the contribution of this branch to the sum in \eqref{eq:t_ave^2 test vtt} is bounded by \eqref{eq:branch contribution in t_ave}.

Any branch with $p_j\ge \ell_1-\Delta/2$ satisfies $p_{\star}-p_j \le  w$ which implies that  $\Delta\ge \tfrac{2}{5}(p_{\star}-p_j)$. By assumption, also, $\Delta=2w/5\ge 2h/5$. Hence, the contribution of this branchto the sum in \eqref{eq:t_ave^2 test vtt}, which is $|c_j|^2/\Delta^2$, is also bounded by \eqref{eq:branch contribution in t_ave}.

Write $I=[u,u+w]$ and let $s=1,2$. On a valid interval $p_\star\in I$, $w\ge h$, and $\Delta=2w/5$. If $p_j\ge\ell_1-\Delta/2=x_{s+1}\ge u$, then $\max\{p_\star-p_j,h\}\le w=(5/2)\Delta$. Otherwise put $d=\ell_1-p_j>w/5$. Since $p_\star-\ell_1\le w$, we have $p_\star-p_j\le w+d\le6d$ and $h\le w\le5d$. In either case the term charged to branch $j$ is at most a constant times $|c_j|^2/\max\{p_\star-p_j,h\}^2$. Summing proves the claimed bound on $t_{\rm avg}^2$. 
Hence,
\[
  t_{\text{ave}}^2 = O\qty(\mathcal L(h,\{p_j\},\ket{\psi_I})\log^2\frac{1}{a}).
\]
There are $N=\Theta(\log(1/h))$ contraction levels. Choose the error amplitude at each one so that $a\le\gamma/4$ and $a^2\le1/4m$. Since $\Delta=2w/5\ge2h/5$, we have $t_{\max}=O(h^{-1}\log(1/a))$ even if a previous test returned an incorrect interval. The ground-space contribution $\mathcal L\ge\gamma^2/h^2$ shows $t_{\max}=O(\sqrt{\mathcal L}\log(1/a)/\gamma)$. For each of the $2N$ tests take failure budget $\xi=\gamma\delta/(8N)$ and internal budget $\beta=\xi/4$. Choose $a=\min\{1/8,\gamma/4,1/(2\sqrt m)\}$. On valid histories use the accurate-construction cost plus $\beta C_{\rm test}$. On the remaining histories use the cap. This makes the probability of any wrong interval at most $\gamma\delta/4$, and \eqref{eq:query for test when aplified} yields the query complexity  as
\begin{equation}
  O\!\left(
    \frac1{\gamma}
  \sqrt{\mathcal L(h,\{p_j\},\ket{\psi_I})}
    \polylog\!\left(\frac1{\delta\gamma h}
    \right)
  \right).
  \label{eq:warm-gap-free-contraction-cost}
\end{equation}
On a wrong interval path each success probability test still terminates. This is because,  $t_{\mathrm{avg}}\le t_{\max}=O(1/h)$ giving a cost factor of $O(1/(\gamma h))$ in the above. Multiplying this  by the $O(\gamma\delta)$ probability of the first wrong interval contributes at most $O(\delta/h)$  in the above bound. Because $\sqrt{\mathcal L}/\gamma\ge1/h$, this is absorbed in the claimed expected query bound. 
\end{proof}

\subsection{Gap-Free Guided State PAC Preparation}

\begin{theorem}\label{thm:gap-free-guided-state-PAC}
  Given a \HidQMAB{} instance $\cE$ and $U_I$ satisfying \eqref{eq:U_I} with overlap $\gamma>0$,
for every $\eps \in (0, 1/8),\delta\in (0, 1/3)$, there exists a quantum algorithm that 
\begin{itemize}[label={--}]
  \item prepares a state with reward at least $\pstar - \eps$ with probability at least $1-\delta$,
  \item uses $O\qty(\frac{1}{\gamma}\sqrt{\mathcal L (\eps, \{p_j\},\ket{\psi_I})} \polylog(\frac1{\eps\gamma\delta }))$ queries to controlled version of $\cE$ and its inverse and the same order of queries to controlled versions of $U_I$ and its inverse,
\end{itemize}
\end{theorem}

\begin{proof}
  Put $\eta=\eps/8$. Run
\cref{thm:warm-gap-free-location} at resolution $\eta$,
with failure probability at most $\gamma\delta/16$, and clip
its estimate $\hat p$ to $[0,1]$. On its correct event,
$|\hat p-p_\star|\le\eta$. If $\hat p\le3\eta$, return
$\ket{\psi_I}$ as every state has nonnegative reward and
$p_\star\le4\eta<\eps$.

Otherwise put $\ell_1=\hat p-\eta$,
$\ell_2=\hat p-2\eta$, and $\Delta=\eta$; these are valid
thresholds. Run \texttt{VGTT} with $ma^2\le1/4$ and
$a^2\le\gamma^2\eps/16$. The best subspace has initial
weight at least $\gamma^2$, so on the correct-estimate event
$$
p_{\mathrm{succ}}\ge\gamma^2(1-ma^2)
\ge 3\gamma^2/4.
$$
Any branch with reward below $\hat p-3\eta/2$ contributes
accepted probability at most $a^2$. Its weight in the
normalized success component is therefore at most
$2a^2/\gamma^2\le\eps/8$. Every remaining branch has
reward at least $p_\star-5\eta/2$.

Use capped variable-time amplification with supplied
success lower bound $p_0=\gamma^2/2$, trace-distance
accuracy $\eps/8$, and an internal failure budget at most
$\gamma\delta/16$. On a successful run, the reward loss is
at most
$
\frac{5\eta}{2}+\frac{\eps}{8}+\frac{\eps}{8}
<\eps.
$
On the correct-estimate event,
\cref{lem:hidden-stopping} gives
$t_{\mathrm{avg}}^2=
O(\mathcal L(\eta,\{p_j\},\ket{\psi_I})
\log^2(1/a))$. Also
$t_{\max}=O(\eta^{-1}\log(1/a))$; both
$t_{\max}$ and $t_{\mathrm{avg}}/\sqrt{p_{\mathrm{succ}}}$
are $O(\sqrt{\mathcal L(\eta)}/\gamma)$ up to logarithms.
The cap is $\widetilde O(1/(\gamma\eta))$ even on an
incorrect-estimate path. Allocating $O(\gamma\delta)$
probability to preprocessing and internal failures makes
their contribution to expected cost
$\widetilde O(\delta/\eta)$. Finally,
$\mathcal L(\eta)\le64\mathcal L(\eps)$ and
$\mathcal L(\eps)\ge\gamma^2/\eps^2$, proving the stated
expected bound and success probability.
\end{proof}

\begin{corollary}[known-gap best-arm identification]\label{cor:known-gap-best-arm from PAC}
  Suppose a lower bound $\Delta$ on the best arm gap  is known. For $0<\eps,\delta<1/3$, one can prepare a selector state $\rho_I$
with $\bra{\phi_{j^\star}}\rho_I\ket{\phi_{j^\star}}\ge1-\eps$
except with probability $\delta$, using
$$
O\!\left(\frac{\sqrt{\mathcal L(\Delta,\{p_j\},\ket{\psi_I})}}{\gamma}
  \polylog\!\left(\frac{1}{\gamma\Delta\eps\delta}\right)\right)
$$
controlled queries to $\cE,\cE^\dagger$ in expectation, and the
same expected upper bound on controlled uses of $U_I,U_I^\dagger$.

\end{corollary}
\begin{proof}[Proof sketch]
  The idea is to estimate $p_\star$ with error $\eps = \Delta/16$  using
\cref{thm:warm-gap-free-location}. Then, set $\ell_2=\hat p -3\Delta/4, \ell_1=\hat p - \Delta/4$ to separate the best and all other rewards because the estimation error is smaller than the gap. We then run {\tt VGTT} with $a$ appropriately chosen as in the proof of \cref{thm:gap-free-guided-state-PAC}. Similarly, we apply capped variable-time amplitude
amplification. The query complexity analysis is similar to that in the proof of \cref{thm:gap-free-guided-state-PAC}.
\end{proof}

\begin{corollary}[Ground state preparation]\label{cor:Low-energy state preparation}
  Given a Hamiltonian $H$ with $\norm{H}\le \alpha$, and an initial state $\ket{\psi_0}$ with overlap $\gamma$ with the ground state, let 
  \[
    \mathcal L_H(\eps,\ket{\psi_0}) := \sum_j \frac{|\braket{\psi_0}{\phi_j}|^2}{(\max\{\eps, E_j-E_0\})^2}.
  \]
  Then,  there are algorithms that output a state $\rho$ such that
  \begin{enumerate}
    \item For $\eps\in (0,2\alpha)$, we have $\tr(H\rho) \le E_0 + \eps$ with high probability, and   $\tO(\frac{\alpha}{\gamma}\sqrt{\mathcal L_H (\eps, \ket{\psi_0})})$ expected queries;
    \item If a lower bound $\Delta$ on the spectral gap is known,  $\bra{\phi_0}\rho\ket{\phi_0} \ge 1 - \epsilon$, with high probability and expected query complexity 
     $\tO(\frac{\alpha}{\gamma}\sqrt{\mathcal L_H (\Delta, \ket{\psi_0})})$. Moreover, the query complexity is never worse than $\tO(\frac{\alpha}{\gamma \Delta})$ (up to logarithmic factors that include $1/\epsilon$). This is at most  $\tO(\frac{\alpha}{\gamma \Delta})$.
  \end{enumerate}

\end{corollary}
\begin{proof}[Proof sketch.]
  This follows by normalizing and shifting the Hamiltonian $H$ as in \cref{lem:Hamiltonian to QMAB}, and then applying \cref{thm:gap-free-guided-state-PAC} to the normalized Hamiltonian. For energy tolerance $\eps$, we set the corresponding reward tolerance $h = \eps/ 32\alpha$. Then,  if $\rho$ has reward at least $p_\star-h$, then from \cref{lem:Hamiltonian to QMAB} we have
  $$
  \tr(H\rho)-E_0\le(\alpha/c)\,[p_\star-\operatorname{rew}(\rho)]
  \le (\alpha/c)h\le\varepsilon .
  $$
  Substitution into the guided PAC bounds gives the claimed expected query counts. For guided energy estimation, clip $\widehat p$ to $[p(\alpha),p(-\alpha)]$ and return $p^{-1}(\widehat p)$. On this interval the inverse is $\alpha/c$-Lipschitz, so the same choice of $h$ suffices. For the known-gap fidelity result use $c\Delta/\alpha$ as a lower bound on the reward gap.
  Hence, $\mathcal L(h,\{p_j\},\ket{\psi_0}) = \alpha^2\Theta(\mathcal L_H(h\alpha,\ket{\psi_0}) )$ completes the proof. 
\end{proof}

\begin{remark}[Comparison with known-gap algorithms]
  \Cref{cor:Low-energy state preparation} gives an instance-dependent improvement over near-optimal algorithms for ground state preparation such as those in \cite{LT20,SommaDeWolf2026,Patel2026}. The dependence on  $\mathcal L$ captures the overlap of the initial state with all  excited state components. This can lead to significant savings when the initial state has low overlap with low-energy excitations. For instance, suppose $ \alpha=1$, $E_0=0.4$, $E_1=0.41$, $E_2=0.9$, $\Delta=E_1-E_0=0.01$, $|c_0|=\gamma=0.01$, $|c_1|^2=0$, and $|c_2|^2=0.9999$. Then $\mathcal L_H(\Delta,\ket{\psi_0})=1+0.9999/(0.5)^2<5$, so the leading factor in the query complexity scales as $\alpha\sqrt{\mathcal L_H}/\gamma<224$, compared to the typical benchmark $\alpha/(\gamma\Delta)=10{,}000$.
\end{remark}

The next statement makes the favorable spectral regime explicit.

\begin{proposition}[Improvement for a favorable initial spectral profile]
\label{prop:warm-favorable-spectrum}
Assume a unique ground state and a known lower bound $\Delta$ on the energy gap. Consider an initial state $\ket{\psi_0}$ with overlap $|c_0| \ge \gamma$ with the ground state.
Fix $K\ge1$ and define the near-excited weight
\begin{equation}
  r_K
  :=
  \sum_{\substack{j\ge1:\\
  E_j-E_0<K \Delta}}|\braket{\psi_0}{\phi_j}|^2.
  \label{eq:warm-near-weight}
\end{equation}
Then
\begin{align*}
  \mathcal L_H(h,\ket{\psi_0})
\le
\frac{|c_0|^2}{h^2}+ 
  \frac{r_K}{\Delta^2}
  +
  \frac{1-|c_0|^2-r_K}{(K \Delta)^2}.
\end{align*}
  In particular, if $h=\Delta$, $|c_0|=O(\gamma)$,
$r_K=O(\gamma^2)$, and $K=\Omega(1/\gamma)$, then the
Hamiltonian query complexity for the known-gap fidelity task
in \cref{cor:Low-energy state preparation} is
$\widetilde O(\alpha/\Delta)$. Compared with the general
bound $\tO(\alpha/(\gamma\Delta))$, this can improve the
leading factor by $\Theta(1/\gamma)$.
\end{proposition}
\begin{proof}
The ground-state contribution is $|c_0|^2/h^2$. Every branch counted by $r_K$ has excitation energy at least $\Delta$, and each remaining excited branch has excitation energy at least $K\Delta$. This gives the displayed three-term bound for every $h>0$. With $h=\Delta$ and the stated assumptions, all three terms are $O(\gamma^2/\Delta^2)$. Substitution in the known-gap fidelity bound completes the proof.
\end{proof}

\begin{remark}[Energy PAC does not certify exact ground-space overlap]
\label{rem:pac-not-ground-fidelity}
Without a positive gap promise, an energy guarantee of the form
$\bra{\psi}H\ket{\psi}\le E_0+\eps$ cannot imply any nonzero overlap
with the exact ground space.  For example, a Hamiltonian with eigenvalues
$E_0$ and $E_0+\eps/2$ admits an excited eigenstate that already satisfies
 the PAC energy criterion while being orthogonal to the ground space.  
\end{remark}

In the adaptive setting, the algorithm can iteratively refine its estimate of the low-energy subspace and adjust the state preparation procedure accordingly.  The idea is to run the PAC learner in \cref{thm:gap-free-guided-state-PAC} with $\eps=1,\frac12, \frac14, \ldots$ and use the output of each stage as the input for the next stage, gradually improving the overlap with the low-energy subspace. If the best arm is unique with a nonzero gap to the next best arm, this procedure will eventually converge to a state with high overlap with the best arm. However,  without additional information, the algorithm cannot verify that it has reached the best arm.

\section{Application to reversible Markov chains}
\label{sec:markov}

Let $P$ be the row-stochastic transition matrix of an ergodic, lazy,
reversible Markov chain on $n\ge 2$ states, with stationary distribution
$\pi$. We use the convention $P_{xx}\ge 1/2$ for laziness. Our goal is
to prepare the coherent stationary state
\[
  \ket{\sqrt{\pi}}=\sum_x\sqrt{\pi_x}\, \ket{x}
\]
without a supplied approximation to it. Measuring this state gives a
sample from $\pi$. More generally, measuring a state within trace
distance $\epsilon$ of it gives a distribution within total variation
distance $\epsilon$ of $\pi$.
We assume controlled access to the transition oracle $O_P$ and its inverse $O_P^\dagger$, where
\[
O_P\lvert x\rangle\lvert0\rangle
=\lvert x\rangle\sum_y\sqrt{P_{xy}}\,\lvert y\rangle.
\]

We first reduce stationary-state preparation to the ground-state preparation  by constructing a block encoding of a Hamiltonian whose unique ground state is $\lvert\sqrt{\pi}\rangle$. We then adapt the variable-time threshold test of \cref{sec:QMAB} to a quantum walk constructed from the same oracle. The stationary state corresponds to phase zero in this walk. We test for zero phase at successively finer resolutions, so modes whose phases are far from zero can be rejected early. A known lower bound on the smallest nonzero phase magnitude determines the finest resolution needed.

\begin{theorem}[Phase-profile stationary-state preparation]
	\label{thm:markov-phase}
	Let $P$ be the transition matrix of an ergodic, lazy, reversible
	Markov chain on $n\ge2$ states with stationary distribution $\pi$.
	Write its eigenvalues as $1=\lambda_1>\lambda_2\ge\cdots\ge\lambda_n\ge0$,
	and set $\theta_j:=\arccos(\lambda_j)$ for $j=2,\ldots,n$.
	Suppose we have controlled access to the transition oracle 
    $O_P\ket{x}\ket{0}=\ket{x}\sum_y\sqrt{P_{xy}}\ket{y}$ and 
    its inverse $O_P^\dagger$, and
	are given a lower bound $0<\underline\theta\le\theta_2$.
	For any $\delta,\epsilon\in(0,1/3)$, there is an
	algorithm that, with probability at least $1-\delta$, prepares a
	state within trace distance $\epsilon$ of
	$\ket{\sqrt\pi}:=\sum_x\sqrt{\pi_x}\ket{x}$. The expected number of calls to $O_P$ and
	$O_P^\dagger$ is
	\begin{equation*}
		O\!\left(
		\Big[
		\frac1{\underline\theta^2}
		+
		\sum_{j=2}^n\frac1{\theta_j^2}
		\Big]^{1/2}
		\polylog\!\left(
		\frac{n}
		{\delta\epsilon\underline\theta}
		\right)
		\right)
	\end{equation*}
	transition oracle queries.  If
	$\underline\theta=\Theta(\theta_2)$, this simplifies to
	\begin{equation}
		\widetilde O\!\left(
		\sqrt{
			\sum_{j=2}^n
			\frac1{\arccos^2(\lambda_j)}
		}
		\right)
		\le
		\widetilde O\!\left(
		\sqrt{
			\frac12
			\sum_{j=2}^n\frac1{1-\lambda_j}
		}
		\right).
		\label{eq:markov-relaxation}
	\end{equation}
\end{theorem}

Define the discriminant
\[
D:=\operatorname{diag}(\sqrt{\pi})\,P\,
\operatorname{diag}(\sqrt{\pi})^{-1}.
\]
Detailed balance makes $D$ symmetric. Since $D$ is similar to $P$, its largest eigenvalue is $1$, which is simple by ergodicity. Moreover, $P\mathbf{1}=\mathbf{1}$ gives $D\lvert\sqrt{\pi}\rangle=\lvert\sqrt{\pi}\rangle$. Thus $-D$ has the unique ground state $\lvert\sqrt{\pi}\rangle$ with energy $-1$. Although $D$ is defined in terms of $\pi$, the following lemma constructs a block encoding of $D$ using only $O_P$ and $O_P^\dagger$.

\begin{lemma}[Block encoding of the discriminant]
	\label{lem:markov-block}
	Let $S_{1\leftrightarrow 2}$ be the swap operator on the two registers, defined by
	$S_{1\leftrightarrow 2}\ket{x,y}=\ket{y,x}$, and set
	\[
	U_D:=O_P^\dagger S_{1\leftrightarrow 2} O_P.
	\]
	Then $U_D$ is a Hermitian unitary and an exact block encoding
	of $D$ with normalization factor $1$:
	\[
	(I\otimes\bra0)U_D(I\otimes\ket0)=D.
	\]
	One use of $U_D$ requires one call each to $O_P$ and
	$O_P^\dagger$. The same query count holds for controlled $U_D$.
\end{lemma}

\begin{proof}
	Since $S_{1\leftrightarrow 2}$ is Hermitian and unitary, so is
	$U_D=O_P^\dagger S_{1\leftrightarrow 2} O_P$. 
    The swap sends $|x',y\rangle$ to $|y,x'\rangle$, so the only term
    contributing to the $(x,x')$ matrix element of the encoded block is
    \[
      \langle x,0|U_D|x',0\rangle
      = \sum_{y,z}\sqrt{P_{xz}P_{x'y}}\,
		\bra{x,z}S_{1\leftrightarrow 2}\ket{x',y}
       =\sqrt{P_{xx'}P_{x'x}}
       =\sqrt{\frac{\pi_x}{\pi_{x'}}}\,P_{xx'}=D_{xx'}.
    \]
    The swap forces $y=x$ and $z=x'$ in the sum. Detailed balance gives
$P_{x'x}=(\pi_x/\pi_{x'})P_{xx'}$, yielding the stated entry of $D$. To control $U_D$, it suffices
    to control $S_{1\leftrightarrow 2}$. Thus one ordinary call to each of $O_P$ and $O_P^\dagger$ suffices even for a controlled use of $U_D$.
\end{proof}

Since the chain is lazy, its eigenvalues satisfy
\[
1=\lambda_1>\lambda_2\ge\cdots\ge\lambda_n\ge0.
\]
The eigenvalues of $-D$ are $-\lambda_1,\ldots,-\lambda_n$.
Its excited levels lie $1-\lambda_j$ above the ground-state
energy $-1$, for $j\ge2$.
Applying the ground-state preparation result to $-D$ gives
the following bound.

\begin{corollary}[Stationary-state preparation from the discriminant]
	\label{cor:markov-direct}
	For any $\delta,\epsilon\in(0,1/3)$, there is an
	algorithm that, with probability at least $1-\delta$, prepares
	a state within trace distance $\epsilon$ of
	$\ket{\sqrt\pi}$. The expected number of calls to $O_P$ and
	$O_P^\dagger$ is
	\[
	O\!\left(
	\left[
	\sum_{j=2}^n\frac1{(1-\lambda_j)^2}
	\right]^{1/2}
	\polylog\!\left(
	\frac{n}
	{\delta\epsilon(1-\lambda_2)}
	\right)
	\right).
	\]
    In particular, the algorithm requires no prior lower bound on the spectral gap $1-\lambda_2$.
\end{corollary}

\begin{proof}
	Set $H=-D$. Its unique ground state is $\ket{\sqrt\pi}$,
	its norm is $1$, and
	\[
	\Delta_{\mathrm{gs}}=1-\lambda_2,
	\qquad
	\Gamma_{\mathrm{gs}}
	=\sum_{j=2}^n\frac1{(1-\lambda_j)^2}.
	\]
	By \cref{lem:markov-block}, $-U_D$ is an exact block encoding
	of $H$ with normalization factor $\alpha=1$.

    Apply \cref{thm:ground} to $H=-D$. The theorem gives an overlap
    guarantee. It suffices to achieve
    $\bra{\sqrt\pi}\rho\ket{\sqrt\pi}\ge 1-\epsilon^2$,
    since the trace distance between $\rho$ and
    $\ketbra{\sqrt\pi}$ is at most
    \[
      \sqrt{1-\bra{\sqrt\pi}\rho\ket{\sqrt\pi}}.
    \]
    Appendix~\ref{app:markov-simulation} gives the implementation
    from $-U_D$ with trace-distance error at most $\epsilon$,
    failure probability at most $\delta$, and only a polylogarithmic
    increase in the expected query bound. Substituting $\alpha=1$ and
    the expressions above for $\Delta_{\mathrm{gs}}$ and
    $\Gamma_{\mathrm{gs}}$ proves the corollary, since each
    block-encoding query uses one call each to $O_P$ and $O_P^\dagger$.
\end{proof}

We next construct a quantum walk in which the stationary state
corresponds to phase zero and each nonstationary mode has phases
$\pm\theta_j$, where $\theta_j=\arccos\lambda_j$. The walk construction is the same two-reflection spectral mechanism underlying Szegedy quantum walks~\cite{Szegedy2004}, here combined with basis-oblivious variable-time rejection of the faster modes.
In the direct reduction, mode $j$ lies $1-\lambda_j$ above the ground
energy. In the walk, its phase is separated from zero by
$\theta_j=\Theta(\sqrt{1-\lambda_j})$. For a slow mode, this larger
separation allows a coarser test. The resulting query
bound depends on $\sum_{j=2}^n\theta_j^{-2}$ and on a known lower
bound on $\theta_2$, the smallest nonzero phase magnitude. We first
give the construction for a general Hermitian block encoding and
then apply it to $U_D$.

\begin{theorem}[Basis-oblivious zero-phase amplification]
	\label{thm:zero-phase}
	Let $U$ be a Hermitian unitary on $B\otimes S$, where $B$ is an
	auxiliary register and $S$ is a system register with known computational
	basis $\{\ket{x}_S\}_{x=1}^n$. 
	Let $D_U$ be the block of $U$ corresponding to $B=0$:
	\[
	D_U:=(\bra{0}_B\otimes I_S)U(\ket{0}_B\otimes I_S).
	\]
	Suppose $D_U$ has eigenvalues
	\[
	1=\lambda_1=\cdots=\lambda_r
	>\lambda_{r+1}\ge\cdots\ge\lambda_n\ge0,
	\qquad 1\le r<n.
	\]
	Let $\cG_U$ be the eigenspace of $D_U$ at eigenvalue $1$, and
	define $\theta_j:=\arccos(\lambda_j)$ for $j>r$.
	Suppose we have controlled access to $U$ and know both the
	multiplicity $r$ and a lower bound
	$0<\underline\theta\le\theta_{r+1}$. For any
	$\delta,\epsilon\in(0,1/3)$, there is an algorithm
	that, with probability at least $1-\delta$, prepares a state on $S$
	within trace distance $\epsilon$ of a state supported
	on $\cG_U$. The expected number of controlled queries to $U$ is 
	\begin{equation}
		O\!\left(
		\left[
		\frac{1}{\underline\theta^2}
		+\frac{1}{r}\sum_{j=r+1}^n\frac{1}{\theta_j^2}
		\right]^{1/2}
		\polylog\!\left(
		\frac{n}{\delta\epsilon\underline\theta}
		\right)
		\right)
		\label{eq:zero-phase-complexity}.
	\end{equation}
\end{theorem}

\begin{proof}[Proof sketch]
	Let $\Pi_0 := (\ket{0}\!\bra{0})_B \otimes I_S$ be the projector onto the subspace in which register $B$
	is in state $\ket{0}$.
	Define the walk operator $Q_U$ by first applying $U$ and then
	reflecting about this subspace:
	\[
	Q_U := (2\Pi_0-I)U.
	\]
	If $D_U\ket{\phi_j}=\ket{\phi_j}$, then $\ket{0}_B\ket{\phi_j}_S$
	has phase zero in this walk. For $j>r$, $\ket{0}_B\ket{\phi_j}_S$
	lies in a plane on which the two phases are $\pm\theta_j$.
	The maximally entangled initialization gives each branch weight
	$1/n$. As in Algorithm~2, we test at successively finer resolutions.
	Here a stage passes only when all its QPE estimates are zero.
	Thus every phase-zero branch passes, while a nonzero phase can be
	rejected once the resolution is fine enough to distinguish it from
	zero. Appendix~\ref{app:markov-zero-phase} proves the phase
	relations, the stopping-time bounds, and the cost of amplification.
\end{proof}

\begin{proof}[Proof of \cref{thm:markov-phase}]
Apply \cref{thm:zero-phase} to $U_D$ from \cref{lem:markov-block},
taking the first register of $U_D$ as $S$ and the second as $B$.
The block at $B=0$ is $D$, whose eigenvalue-one eigenspace is
spanned by $\ket{\sqrt\pi}$. Thus $r=1$. Each controlled use of
$U_D$ requires one call each to $O_P$ and $O_P^\dagger$, giving
the stated expected query bound.

If $\underline\theta=\Theta(\theta_2)$, then
$\underline\theta^{-2}=O(\theta_2^{-2})$, and $\theta_2^{-2}$
is already the first term in the sum. For $j\ge2$,
$0<1-\lambda_j=1-\cos\theta_j\le\theta_j^2/2$, so
$\theta_j^{-2}\le [2(1-\lambda_j)]^{-1}$.
Summing over $j$ gives the second bound.
\end{proof}

\subsection{Comparison with prior stationary-state preparation}
\label{sec:markov-comparison}

We compare the number of transition-oracle queries needed to prepare
$\ket{\sqrt\pi}$ using a fixed-resolution phase test and a variable-time
phase test. Both algorithms start from the same maximally entangled
state and use the same supplied lower bound
$\underline\theta=\Theta(\theta_2)$.

The fixed-resolution test uses the finest grid of
Appendix~\ref{app:markov-zero-phase} on every branch. Repeating QPE
at this resolution and accepting only when all estimates are zero
makes the acceptance probability of each nonstationary mode at most
$\epsilon/(2n)$. The stationary component passes with certainty and
has initial weight $1/n$. Each test costs $\tO(1/\theta_2)$ queries,
and amplitude amplification uses $O(\sqrt n)$ applications of the
test and its inverse in expectation. This gives an expected
\begin{equation}
  \tO\!\left(\frac{\sqrt n}{\theta_2}\right)
  = \tO\!\left(\sqrt{\frac{n}{\delta_P}}\right),
  \qquad \delta_P:=1-\lambda_2(P),
  \label{eq:markov-gap-benchmark}
\end{equation}
transition-oracle queries, since $\delta_P=\Theta(\theta_2^2)$.
Preparation from the uniform superposition in~\cite{Orsucci2018}
has the same worst-case scaling.

The variable-time test can reject mode $j$ once the resolution is
fine enough to distinguish $\theta_j$ from zero. In the phase sum
of \cref{thm:markov-phase}, mode $j$ contributes $1/\theta_j^2$,
while the slowest mode contributes $1/\theta_2^2$. Measuring each
contribution relative to that of the slowest mode gives the effective
number of slow modes
\begin{equation}
  n_{\mathrm{eff}}^{\mathrm{MC}}
  :=\sum_{j=2}^n\left(\frac{\theta_2}{\theta_j}\right)^2.
  \label{eq:markov-effective-modes}
\end{equation}
The first term equals one and every term is at most one, so
$1\le n_{\mathrm{eff}}^{\mathrm{MC}}\le n-1$.
Since $\underline\theta^{-2}=O(\theta_2^{-2})$, the first term of
the phase sum absorbs the cost of the finest resolution. Thus
\cref{thm:markov-phase} gives an expected
\begin{equation}
  \tO\!\left(\frac{\sqrt{n_{\mathrm{eff}}^{\mathrm{MC}}}}{\theta_2}\right)
  = \tO\!\left(\sqrt{\frac{n_{\mathrm{eff}}^{\mathrm{MC}}}{\delta_P}}\right)
  \label{eq:markov-effective-cost}
\end{equation}
transition-oracle queries. For this initialization, the leading
factor in \eqref{eq:markov-gap-benchmark} exceeds that in
\eqref{eq:markov-effective-cost} by a factor of
$\sqrt{n/n_{\mathrm{eff}}^{\mathrm{MC}}}$. This factor grows with
$n$ when $n_{\mathrm{eff}}^{\mathrm{MC}}=o(n)$.

For example, suppose all but at most $k$ nonstationary modes have
phase magnitude at least $\theta_{\mathrm{bulk}}>0$. Each exceptional
mode contributes at most $1/\theta_2^2$ to the phase sum, and each
remaining mode contributes at most $1/\theta_{\mathrm{bulk}}^2$.
The expected number of transition-oracle queries is therefore
\begin{equation}
  \tO\!\left(
    \sqrt{\frac{k}{\delta_P}+\frac{n}{\theta_{\mathrm{bulk}}^2}}
  \right).
  \label{eq:markov-favorable-spectrum}
\end{equation}

\Cref{lem:markov-two-block-example} gives a chain whose stationary distribution may be nonuniform
and is not supplied to the algorithm. For $\eta=1/n$, it has one slow
mode with $1-\lambda_2=1/(2n)$, while $\lambda_j=1/2$ for $j\ge3$.
With the valid lower bound $\underline\theta=1/\sqrt n$, the walk bound
in \cref{thm:markov-phase} is $\tO(\sqrt n)$. The direct discriminant bound
in \cref{cor:markov-direct} and the fixed-resolution bound in \eqref{eq:markov-gap-benchmark} are both
$\tO(n)$. The comparison with \eqref{eq:markov-gap-benchmark} holds the initialization
fixed. On this family, a single transition query can also prepare a
state with constant stationary overlap (see the calculation following \cref{lem:markov-two-block-example}). Starting from that state, a fixed-resolution test likewise uses
$\tO(\sqrt n)$ queries. 

Several algorithms use information from a sequence of chains. Wocjan
and Abeyesinghe start from the first coherent stationary state and use
a lower bound on the overlap between consecutive states~\cite{Wocjan2008}.
Orsucci, Briegel, and Dunjko start with classical stationary samples. For a slowly
evolving sequence with constant consecutive fidelity and spectral gaps
at least $g$, their per-step bound is
$\tO(n^{1/4}/\sqrt g)$~\cite{Orsucci2018}. 
Zhao improves the dependence on the minimum consecutive fidelity
in the method of Wocjan and Abeyesinghe and uses one working ancilla
in addition to the walk registers~\cite{Zhao2026}.
Our algorithm starts from a single chain. Its maximally entangled
initial state can be prepared from the state labels alone, without
stationary samples or a previously prepared coherent stationary state.

Other approaches prepare the coherent stationary state of a single
chain. Li and Shang use a bound on the hitting time of each possible
target vertex~\cite{LiShang2023}. Chakraborty, Luh, and Roland use
Hamiltonian evolution and von Neumann measurements, with a cost measured
in evolution time~\cite{ChakrabortyLuhRoland2020}. Given an independent
or grand coupling with finite coupling time, Temme and Wocjan bound the
number of channel applications from any initial state in terms of the
coupling time and $\log(1/\pi_{\min})$, where
$\pi_{\min}=\min_x\pi_x$~\cite{TemmeWocjan2025}. For finite-time
evolution, Apers and Sarlette approximate
$D^t|v\rangle/\|D^t|v\rangle\|$ from a specified initial state
$|v\rangle$ when the denominator is nonzero, using walk steps and
reflections about $|v\rangle$~\cite{ApersSarlette2019}.
Our walk algorithm uses the transition oracle for $P$ and a supplied
lower bound on its smallest nonzero walk phase. It requires no
hitting-time bound or coupling. Its expected number of transition-oracle
queries depends on the full phase profile because modes with larger
phases can be rejected earlier. Equations~\eqref{eq:markov-gap-benchmark}
and~\eqref{eq:markov-effective-cost} quantify the gain from this
early rejection relative to a fixed-resolution test with the same
oracle, phase bound, and initialization.

\appendix

\section{Hidden Basis Spectral Amplification and Estimation}\label{app:vt-gtt}
\subsection{Phase Estimation Lemma}
Let $T$ be a $t$-qubit phase register, where $t\ge2$, and let $N_t:=2^t$. For $x,y\in[0,1)$, let
$\dist_{\mathbb T}(x,y):=\min_{k\in\mathbb Z}|x-y-k|$ denote circular distance modulo one.

\begin{lemma}[Theorem~11 of~\cite{Brassard2002}]
\label{lem:QPE}
Let $W$ be a unitary and let $\ket{v_\varphi}$ be a normalized eigenvector satisfying
$W\ket{v_\varphi}=e^{2\pi i\varphi}\ket{v_\varphi}$ for $\varphi\in[0,1)$.
Then the standard $t$-qubit $\QPE_t$ unitary satisfies
\[
  \QPE_t(W)\ket{0^t}\ket{v_\varphi}
  =
  \sum_{y=0}^{N_t-1}a_y(\varphi)\ket y\ket{v_\varphi},
\]
where 
\[
  a_y(\varphi) 
  = 
  \frac1{N_t}\sum_{m=0}^{N_t-1} 
  e^{2\pi i m(\varphi-y/N_t)}.
\]
Moreover, if $Y$ denotes the phase-register measurement outcome, then
\[
  \Pr\!\left[
    \dist_{\mathbb T}\!\left(\frac{Y}{N_t},\varphi\right)
    \le\frac1{N_t}
  \right]
  \ge\frac8{\pi^2}.
\]
\end{lemma}
\subsection{Variable time \GTT}\label{app:VGTT-details}
\begin{algorithm}[ht]
\caption{{\tt VGTT}$(\cE,\ket{\Psi}_{I},\ell_2,\ell_1,a)$}
\label{alg:variable-time-GTT}
\begin{algorithmic}[1]
\Require Hidden environment $\cE$; $0\le\ell_2<\ell_1\le1$; $0<a<1/4$.
\State $\Delta\gets\ell_1-\ell_2$
\State $m\gets\lceil\log_2(1/\Delta)\rceil+2$
\State Initialize registers $A,  (C_1,P_1),\ldots,(C_m,P_m), C_{m+1}$ to $\ket{0}$ and $F$ to $\ket{1}$.
\State Change registers $I,A$ to  $\cE_{IA}\ket{\Psi}_{I}\ket{0}_A$
\For{$r=1,\ldots,m$}
  \State $\epsilon_r\gets2^{-r}$
  \State If $\ell_1-3\epsilon_r/2\ge0$, controlled on $C_1=\cdots=C_{r-1}=0$, apply $\GTT(\epsilon_r/2,a;\ell_1-3\epsilon_r/2)$ to $(I,A,C_r,P_r)$.
  \State Apply $\operatorname{CNOT}_{C_r\rightarrow F}$
\EndFor
\State If $C_1=\cdots=C_m=0$, flip $C_{m+1}$
\end{algorithmic}
\end{algorithm}

\begin{lemma}[Variable-time threshold test]\label{app:lem:vt threshold test}
  The variable-time \GTT (\cref{alg:variable-time-GTT}) outputs a state such that if $p_j \ge \ell_1 - \Delta/8$, the amplitude of $\ket{1}_F$ is at least $\sqrt{1 - m a^2}$, and if $p_j \le \ell_1 - \Delta/2$, the amplitude of $\ket{0}_F$ is at least $\sqrt{1 - a^2}$. 
\end{lemma}
\begin{proof}
  Let $\epsilon_r := 2^{-r}$ for $r\in[m]$. 
If $p_j \ge \ell_1 - \Delta/8$, then the choice of $m$ implies
$\epsilon_m>\Delta/8$, and therefore
$p_j\ge\ell_1-\epsilon_r$ for every $r\le m$.  Every executed call $\GTT(2^{-r-1},a;\ell_1-3\cdot2^{-r-1})$ is in the high-promise region.  A union bound over the mutually exclusive first-rejection events gives rejection probability at most $ma^2$.

If $p_j \le \ell_1 - \Delta/2$, let $x_j:=\ell_1-p_j\geq\Delta/2.$ Let $r_j$ be the first stage satisfying $2\epsilon_{r_j}\le x_j$.  Such a stage exists because $2\epsilon_m\le\Delta/2$.  Conditional on the branch still being active before stage $r_j$, then \cref{lem:threshold-test-single-branch} implies the probability of the high outcome $C_{r_j}=0$ by at most $a^2$. Therefore, the success probability is at most $a^2$.
\end{proof}

Let $\ket{\Psi}_{RI}=\sum_j c_j\ket{\zeta_j}_R\ket{\phi_j}_I$ be a normalized input, set $\ket{\xi_j}_{RI}:=\ket{\zeta_j}_R\ket{\phi_j}_I$, and let VGTT act on $I$ while leaving $R$ untouched; $R$ may be trivial.
\begin{lemma}
\label{lem:VT-GTT-output}
Let $\ket{\Phi}$ be the output of
\cref{alg:variable-time-GTT}.  There exists a state
$\ket{\Phi'}$ with Fidelity $|\braket{\Phi}{\Phi'}|^2 \ge 1-ma^2$
and
\begin{align*}
  \ket{\Phi'}
  ={}&
  \sum_{j: p_j\ge \ell_1-\Delta/8}
  c_j \ket{\xi_j}_{RI}\ket{\Omega_{j,1}}_{ACP}\ket{1}_F
  \\
  &+
  \sum_{j: p_j\le\ell_1-\Delta/2}
  c_j \ket{\xi_j}_{RI}\ket{\Omega_{j,0}}_{ACP}\ket{0}_F
  \\
  &+
  \sum_{j: \ell_1-\Delta/8>p_j> \ell_1-\Delta/2}
  c_j \ket{\xi_j}_{RI}
  \left(
    \beta_{j,1}\ket{\Omega_{j,1}}_{ACP}\ket{1}_F
    +
    \beta_{j,0}\ket{\Omega_{j,0}}_{ACP}\ket{0}_F
  \right),
\end{align*}
where $|\beta_{j,0}|^2+|\beta_{j,1}|^2=1$.
\end{lemma}

\begin{proof}

The proof follows from the branchwise analysis in \cref{lem:threshold-test-single-branch} and \cref{lem:vt threshold test}. Summing over the branches and direct Fidelity calculation yields the claimed overall Fidelity bound.
\end{proof}

\subsection{Variable time amplification}

Note that \cref{alg:variable-time-GTT} stops at different times for each branch. Hence it is a variable time quantum algorithm (see \cite{Ambainis2012} for the definition and analysis of variable-time quantum algorithms). Ambainis' framework allows for improved query complexity compared to standard amplification, and allows us to amplify the success probability of variable-time quantum algorithms. 

We use the following standard VTAA/VTAE consequence~\cite{Ambainis2012,Childs2017,Chakraborty2019,WYLC21}.  It allows us to amplify the success probability of variable-time algorithms and estimate it efficiently.

\begin{theorem}[cf.~Theorem 1 of \cite{Ambainis2012}]
\label{thm:vtaa-vtae}
Suppose $\cA$ is a variable-time quantum algorithm with success probability $p_{\mathrm{succ}}>0$, with stopping times $t_1, t_2, \dots, t_m$ and probabilities $p_1, p_2, \dots, p_m$ of stopping at each respective time, where $\sum_{r=1}^m p_r = 1$. Define 
\begin{equation}
  t_{\mathrm{avg}} := \sqrt{\sum_{r=1}^m p_r t_r^2}, \qquad Q_{\mathrm{VT}}
  :=
  {t_{\max}\log(2+t_{\max})}
  +
  \frac{t_{\mathrm{avg}}}{\sqrt{p_{\mathrm{succ}}}}
  {\log(2+t_{\max})},
\end{equation}
where 
  $t_{\max} := \max_r t_r$.
Then 
\begin{enumerate}
\item There is an algorithm $\cA'$ that prepares the normalized success component of $\cA$ to trace-distance error $\gamma$ and classical failure probability $\delta$ using
\begin{equation}
  O\!\left(
    Q_{\mathrm{VT}}
    \polylog\!\left(
      \frac{t_{\max}}{\gamma\delta}
    \right)
  \right)
\end{equation}
queries to $\cA$;
\item There is an algorithm that for every $\zeta,\delta\in(0,1/3)$ estimates $p_{\mathrm{succ}}$ to relative error $\zeta$ with failure probability at most $\delta$ using
\begin{equation}
  O\!\left(
    \frac{Q_{\mathrm{VT}}}{\zeta}
    {\log^2(2+t_{\max})}
    {\log\log\!\left(
      2+\frac{t_{\max}}{\delta}
    \right)}
  \right)
\end{equation}
queries.
\end{enumerate}

\end{theorem}
To use this theorem, we need to understand the stopping times of \cref{alg:variable-time-GTT}, which is provided by the following lemma.
\begin{lemma}[Stopping times of {\tt VGTT}]
\label{lem:hidden-stopping}
Let $t_r$ be the query complexity through stage $r$ of
\cref{alg:variable-time-GTT}.  Then
\begin{equation*}
  t_r
  =
  O\!\left(
    2^r\log\frac1a
  \right),
  \qquad
  t_{\max}
  =
  O\!\left(
    \frac1\Delta\log\frac1a
  \right).
\end{equation*}

Let $c_j$ be the amplitude of the initial state $\ket{\Psi}$ on branch $j$. Then
\begin{equation*}
  t_{\mathrm{avg}}^2 =  O\!\left[
    \left(
      \sum_{j:p_j\ge\ell_1-\Delta/2}\frac{|c_j|^2}{\Delta^2}
      +
      \sum_{i: p_i < \ell_1-\Delta/2}
      \frac{|c_i|^2}{(\ell_1-p_i)^2}
    \right)
    \log^2\frac1a
  \right].
\end{equation*}
\end{lemma}

\begin{proof}
Stage $r$ invokes \GTT~with precision $2^{-r}$ and therefore costs
$O(2^r\log(1/a))$ queries.  Summing the geometric series gives the first two bounds.
For $p_j\ge\ell_1-\Delta/2$, charge the branch the full $O(\Delta^{-2}\log^2(1/a))$ cost. Otherwise put $x_j=\ell_1-p_j>\Delta/2$ and let $r_j$ be the first stage with $2\epsilon_{r_j}\le x_j$. Then $\epsilon_{r_j}=\Theta(x_j)$, and $t_{r_j}=O(x_j^{-1}\log(1/a))$. The low-promise test at $r_j$ continues with conditional probability at most $a^2$. Every subsequent stage is also low-promise and, even conditional on all prior workspace, its fresh test continues with probability at most $a^2$, by \cref{lem:threshold-test-single-branch}. Hence, the probability that     the branch is still active after stage $r_j+s$ is at most $a^{2(s+1)}$. Since $t_{r_j+s}^2=O(4^s x_j^{-2}\log^2(1/a))$, the tail is bounded by a constant times $x_j^{-2}\log^2(1/a)\sum_{s\ge0}(4a^2)^s$. This converges for $a<1/4$ and proves the stated weighted bound.

\end{proof}

Theorem 23 \cite{Chakraborty2019} extends the variable-time amplitude amplification to the case where the success probability is lower bounded by a known $p_0>0$. We need to extend \cref{thm:vtaa-vtae} to the setting where the success probability conditioned on a correct preprocessing event is   at least $p_0>0$. 
\begin{lemma}[Capped promise amplification]
\label{cor:capped-promise-vtaa}
{Let $\mathcal A$ be a variable-time algorithm as in
\cref{thm:vtaa-vtae}, with known maximum stopping time $t_{\max}$.
Suppose that, for every outcome of an external classical preprocessing
event $G$, the success probability of $\mathcal A$ is at least a known
$p_0>0$. For $\eta,\beta,\delta\in(0,1/3)$, there is a quantum algorithm
$\mathcal A'$ with a success/failure flag and a deterministic query cap
$$
C_0=O\!\left(
  \frac{t_{\max}}{\sqrt{p_0}}\,
  \polylog\!\left(
    \frac{t_{\max}}{p_0\eta\beta\delta}
  \right)\right)
$$
that  holds on every execution, including when $G$ fails and
$p_{\rm succ}=0$.

For every   outcome in $G$, with probability at least
$1-\beta-\delta$, the algorithm flags success and outputs a state within
trace distance $\eta$ of the normalized successful component of
$\mathcal A$. Moreover, except with probability at most $\beta$ over
its internal construction, its total query count, including construction
and output repetitions, is
$$
O\!\left(
  Q_{\rm VT}\,
  \polylog\!\left(
    \frac{t_{\max}}{p_0\eta\beta\delta}
  \right)\right),
$$
where $Q_{\rm VT}$ is defined in \cref{thm:vtaa-vtae} for that outcome.
Its expected query count on that outcome is at most this bound plus
$\beta C_0$.}
\end{lemma}

\begin{proof}
{Apply the adaptive construction of
\cite[Theorem~23]{Chakraborty2019} with preparation probability one,
the supplied success lower bound $p_0$, and internal-estimation failure
budget $\beta$. When its stage estimates are accurate, constructing the
amplifier and running it once cost $O(Q_{\rm VT})$ up to the displayed
logarithmic factors and give a constant heralded success probability.
Repeat the resulting circuit $O(\log(1/\delta))$ times. Conditional on a
successful herald, variable-time amplification preserves the normalized
successful component. We use the constant-success construction, not
the separate mindful-amplification procedure; in the exact-query model
the output is therefore exact, and the stated $\eta$ also accommodates
appropriately bounded implementation error.

On $G$, the inequalities $t_{\rm avg}\le t_{\max}$ and
$p_{\rm succ}\ge p_0$ bound the accurate-construction query count by
$C_0$ after choosing its implicit constant sufficiently large. Count
every query and abort with a failure flag if the count reaches $C_0$.
This guarantees termination even when the promise fails. On $G$,
a cap hit is charged to the internal-construction failure event, of
probability at most $\beta$; failure of all heralded repetitions has
probability at most $\delta$. Finally, the inaccurate-construction
event adds at most $\beta C_0$ to the expected cost.}
\end{proof}

\subsection{Success probability test}
In the \HidQMAB{} with given initial state, we use the success probability of {\tt VGTT} to test whether the best arm is included or not. For that we present the following result which is a  consequence of variable-time amplitude estimation that handles the possibility \(p_{\mathrm{succ}}=0\) by adding a branch with known success probability (see \cite{Chakraborty2019}). 

{\begin{corollary}[Variable-time success-probability test]
\label{cor:variable-time-promise-test}
Let $\cA$ be a coherent variable-time quantum algorithm with stopping
times $1\le t_1<\cdots<t_m=t_{\max}$.
Assume coherent controlled access to the stages of $\cA$ and their
inverses. Given $0\le b<a\le1$, $\delta\in(0,1)$, and an
internal-estimation failure budget $0<\beta\le\delta/4$, there is an
algorithm $\cA'$ that distinguishes
\begin{equation}
  p_{\mathrm{succ}}>a
  \qquad\text{from}\qquad
  p_{\mathrm{succ}}<b
\end{equation}
with probability at least $1-\delta$. $\cA'$ uses internal estimates for the stages of $\cA$ that succeed with probability at least $1-\beta$. When these estimates are accurate,  total query count is
\begin{equation}
  C_{\rm good} = O\!\left(
    \frac{a t_{\max}+\sqrt a\,t_{\mathrm{avg}}}{a-b}
    \polylog\!\left(\frac{2+t_{\max}}{a\beta\delta(a-b)}\right)
  \right),
\end{equation}
and every run uses at most
$$
C_{\rm test}=O\!\left(
  \frac{(a+\sqrt a)t_{\max}}{a-b}
  \polylog\!\left(\frac{2+t_{\max}}{a\beta\delta(a-b)}\right)
\right)
$$
queries. In addition, a cap hit is reported as failure. For each fixed input, the
expected query count is at most $C_{\rm good}+\beta C_{\rm test}$.
\end{corollary}

\begin{proof}
Set $g:=a-b>0$. Construct a variable-time algorithm $\cB$ with a uniform
control bit. On one branch, run $\cA$ and copy its success flag; on the
other, prepare the flag with success probability $a$ and stop after
constant time. The branches have orthogonal control states, so
\begin{equation}
  q:=\Pr[\cB\text{ succeeds}]
    =\frac{p_{\mathrm{succ}}+a}{2}
    \ge\frac a2.
\end{equation}
This known bound holds even when $p_{\mathrm{succ}}=0$. The maximum and
root-mean-square stopping times of $\cB$ are $O(t_{\max})$ and
$O(t_{\mathrm{avg}})$, respectively.

Apply the constructive variable-time amplitude-estimation procedure of
\cite[Theorem~23]{Chakraborty2019} to $\cB$ with relative error
$\zeta=g/(8a)$. Allocate $\beta$ to inaccurate adaptive-stage estimates
and $\delta-\beta$ to the final estimate $\widehat q$. On accurate
stage estimates, its total query cost is
\begin{equation*}
  O\!\left(
    \frac{1}{\zeta}
    \left[t_{\max}+\frac{t_{\mathrm{avg}}}{\sqrt q}\right]
    \polylog\!\left(\frac{2+t_{\max}}{a\beta\delta g}\right)
  \right)
  =
  O\!\left(
    \frac{a t_{\max}+\sqrt a\,t_{\mathrm{avg}}}{g}
    \polylog\!\left(\frac{2+t_{\max}}{a\beta\delta g}\right)
  \right).
\end{equation*}
Since $t_{\mathrm{avg}}\le t_{\max}$, a sufficiently large constant in
$C_{\rm test}$ bounds this cost. Count construction and final-estimation
queries and stop with a failure flag at the cap. A cap hit then has
probability at most $\beta$; an inaccurate final estimate has
probability at most $\delta-\beta$. The inaccurate-stage event adds at
most $\beta C_{\rm test}$ to the expected cost.

Output the high-probability case if $\widehat q>a-g/4$. If
$p_{\mathrm{succ}}>a$, then $q>a$ and an accurate estimate satisfies
\begin{equation}
  \widehat q\ge(1-\zeta)q
  >(1-\zeta)a=a-\frac g8>a-\frac g4.
\end{equation}
If $p_{\mathrm{succ}}<b$, then $q<a-g/2$ and
\begin{equation}
  \widehat q\le(1+\zeta)q
  <(1+\zeta)\left(a-\frac g2\right)
  \le a-\frac{3g}{8}<a-\frac g4.
\end{equation}
Thus the decision fails with probability at most
$\beta+(\delta-\beta)=\delta$.
\end{proof}
}

\subsection{Proof of \cref{lem:spec-shrink}}\label{app:proof:spec-shrink}
\begin{proof}
Write $I=[u,u+w]$ and $x_s=u+sw/5$ for $s=0,\ldots,5$.
We implement the artificial reward-one arm used in
\cite[Algorithm~3]{WYLC21}. Extend the selector space by a known
orthogonal state $\ket{\perp}$, and extend the arm space by a known
state $\ket{\mathrm{art}}$ orthogonal to the original arm space.
Set
\[
  \Pi'=\Pi\oplus\ket{\mathrm{art}}\!\bra{\mathrm{art}}.
\]
Define $\mathcal E'$ to act as $\mathcal E$ on the original
selector and arm spaces, as the identity on the original selector
tensored with $\ket{\mathrm{art}}$, and, on selector
$\ket{\perp}$, as a known unitary that swaps $\ket0_A$ and
$\ket{\mathrm{art}}_A$. This block-diagonal definition is unitary.
Each controlled use of $\mathcal E'$ or its inverse uses at most
one controlled query to $\mathcal E$ or its inverse. The additional
arm has reward one even when the original projector $\Pi$ is zero.

Prepare a maximally entangled state on the extended selector and
reference registers. In the extended hidden basis it is
\[
\ket{\Phi_{n+1}}
=\frac1{\sqrt{n+1}}
 \left(
   \sum_{j=1}^n
     \ket{\phi_j^*}_R\ket{\phi_j}_I
   +\ket{\perp}_R\ket{\perp}_I
 \right).
\]
Thus every original arm and the artificial arm has initial
squared weight $1/(n+1)$.

For $s=1,2$, run \texttt{VGTT} for $\mathcal E'$ with
$\ell_2=x_s$, $\ell_1=x_{s+2}$, and $\Delta=2w/5$.
Let $m$ be its number of stages and choose the threshold-test
error amplitude so that $a^2\le1/[100(n+1)m]$.
Write $q_s$ for the probability of its final $F=1$ flag.
Use variable-time amplitude estimation to obtain
$\widehat q_s$ with relative error at most $1/20$ and
failure probability at most $\delta/2$. Define
\[
 B_s:=\mathbf1\!\left\{
       \widehat q_s>\frac{k+1/2}{n+1}
     \right\}.
\]
Because the artificial arm is always in the high-promise region,
$q_s\ge(1-ma^2)/(n+1)\ge1/[2(n+1)]$, regardless of whether
$p_k$ lies in $I$.

If $p_k\le x_{s+1}=\ell_1-\Delta/2$, at most $k$ arms,
including the artificial arm, can have acceptance probability
greater than $a^2$. Hence
\[
 q_s\le\frac{k}{n+1}+a^2,
\]
and an accurate estimate gives $B_s=0$. If
$p_k\ge x_{s+2}-w/20=\ell_1-\Delta/8$, at least $k+1$
arms, including the artificial arm, pass with probability
at least $1-ma^2$. Hence
\[
 q_s\ge\frac{(k+1)(1-ma^2)}{n+1},
\]
and an accurate estimate gives $B_s=1$. The stated error
and estimation parameters leave a strict margin around
$(k+1/2)/(n+1)$ for both $k=1$ and $k=2$. Consequently,
on the accurate-estimate event,
\[
 B_s=0\Longrightarrow p_k<x_{s+2}-w/20,
 \qquad
 B_s=1\Longrightarrow p_k>x_{s+1}.
\]

Return $[x_0,x_3]$ for $(B_1,B_2)=(0,0)$,
$[x_2,x_5]$ for $(1,1)$, and $[x_1,x_4]$ otherwise.
Each interval has width $3w/5$. When both estimates are
accurate and $p_k\in I$, the implications above show that
the returned interval contains $p_k$. In particular, $(0,1)$
cannot occur on that event: it would imply both $p_k<x_3$
and $p_k>x_3$.

For the query bound, the artificial branch gives the known
success-probability lower bound $q_s\ge1/[2(n+1)]$.
Apply the adaptive variable-time estimation construction of
\cite[Theorem~23]{Chakraborty2019}, counting every query and
aborting with a reported failure if the count exceeds
\[
 O\!\left(\frac{\sqrt n}{w}
     \polylog\!\left(\frac{n}{\delta w}\right)\right).
\]
On accurate internal estimates this cap is not reached:
$t_{\max}=O(w^{-1}\log(1/a))$ and
$t_{\mathrm{avg}}\le t_{\max}$. The cap therefore gives the
claimed unconditional worst-case query bound, including
on an input interval that does not contain $p_k$.

If the query cap is reached, return the fixed interval
$J=[u,u+3w/5]$ and record an internal failure flag.
Thus $\SpecShrink$ always returns an interval of width $3w/5$.
A cap hit is charged to its stated failure budget; the
correct-interval guarantee is asserted only off that event.

For the instance-dependent bound, suppose $p_k\in I$ and
$w\ge\Delta_{\mathrm{arm}}/8$. The stopping-time lemma,
with equal branch weights, gives
\[
 t_{\mathrm{avg}}^2
 =O\!\left(\frac{\log^2(1/a)}{n+1}
 \left[
 \frac{|\{j:p_j\ge\ell_1-\Delta/2\}|}{w^2}
 +\sum_{j:p_j<\ell_1-\Delta/2}
       \frac1{(\ell_1-p_j)^2}
 \right]\right),
\]
where the first set includes the artificial arm.
Because $p_k\in I$ and $p_\star-p_k\le\Delta_{\mathrm{arm}}$
for $k\in\{1,2\}$, we have
$p_\star-\ell_1<9w$. A nonbest original arm in the first
set satisfies $p_\star-p_j<10w$. For an arm in the second
set, put $d_j=\ell_1-p_j>w/5$; then
$p_\star-p_j<9w+d_j<46d_j$.
Thus the contributions of nonbest original arms are bounded
by constant multiples of their terms in $\Gamma$.
The best and artificial arms contribute $O(w^{-2})=O(\Gamma)$,
since $w\ge\Delta_{\mathrm{arm}}/8$.
Together with $q_s\ge1/[2(n+1)]$, the variable-time
estimation bound is
$O(\sqrt\Gamma\,
\polylog(n/(\delta\Delta_{\mathrm{arm}})))$
on the accurate-construction event. The two estimation
failure budgets sum to at most $\delta$.
\end{proof}

\subsection{Proof of \cref{thm:spec-locate}}\label{app:proof:spec-locate}
\begin{proof}
Without loss of generality, relabel the arms so that $p_\star=p_1>p_2\geq \cdots \geq p_n$.
Call an attempt good if every call to $\SpecShrink$ begins with an interval containing its target $p_k$, produces probability estimates within their stated error tolerances, and returns an interval containing $p_k$.
By a union bound and
\cref{lem:spec-shrink}, attempt $s$ is good with conditional probability at least $1-\beta_s$, even after conditioning on the entire history before the attempt.

On a good attempt, the intervals have common width
$
  w_q=\left(\frac35\right)^q
$
after $q$ iterations and contain $p_1$ and $p_2$.  For a good attempt $q$, $p_1\in I_1,$ and $p_2\in I_2$ which means that $\min I_1 \le p_1\le \min I_1+w_q,$ and $\max I_2 -w_q \le p_2\le \max I_2$. Hence, if
$w_q<\Delta_{\mathrm{arm}}/4$, then
\begin{equation*}
  \min I_1-\max I_2\ge (p_1-w_q) - (p_2+w_q)
 =
  \Delta_{\mathrm{arm}}-2w_q
  >
  2w_q,
\end{equation*}
so Line \ref{line:if speclocate} in \cref{alg:spec-locate} accepts and the attempt returns.  Let $r_*$ be the first integer with
$w_{r_*}<\Delta_{\mathrm{arm}}/4$.  The width at the first forced return satisfies
$
  w_{r_*}
  \ge
  \frac35\cdot\frac{\Delta_{\mathrm{arm}}}{4}
  =
  \frac{3\Delta_{\mathrm{arm}}}{20}.
$
Therefore, taking $\mu=\frac{1}{2}(\max I_2+\min I_1)$ and $\Delta = \min I_1-\max I_2\ge 2 w_{r_*}\ge \frac{3\Delta_{\mathrm{arm}}}{10}$ proves the spectral gap location claim. 

An incorrect output can occur only in a bad attempt.  Hence
\begin{equation*}
  \Pr[\text{incorrect output}]
  \le
  \sum_{s\ge1}\beta_s
  <\delta.
\end{equation*}
This proves the success probability bound. Next, we prove the almost sure termination of the algorithm.  Note that for any $s\ge r_*$, since $w_s\le w_{r_*}\le \Delta_{\mathrm{arm}}/4$ per the above equation,  a good attempt must be accepted in Line \ref{line:if speclocate} and hence terminate.  Thus the conditional probability of reaching attempt $s+1$ after reaching attempt $s$ is at most $\beta_s$.  
This implies that for $s>r_*$, reaching attempt $s$ requires every attempt
$r_*,r_*+1,\ldots,s-1$ to be bad.  Therefore
\begin{equation*}
  \Pr[\text{reach }s]
  \le
  \prod_{q=r_*}^{s-1}\beta_q.
\end{equation*}
The product decreases superexponentially. Hence, it follows that the probability of reaching arbitrarily large attempts is zero, proving almost-sure termination.

It remains to bound the query expectation.  Let $G_s$ be the query cost of attempt $s$ on its good event, and let $C_s$ be its unconditional worst-case cost.  For $s\le r_*$, every good-path shrink call has input width at least $\Delta_{\mathrm{arm}}/4$, so
\begin{equation*}
  G_s
  =
  O\!\left(
    s\sqrt{\Gamma}\,
    \polylog\!\left(\frac{n8^s}{\delta\Delta_{\mathrm{arm}}}\right)
  \right)
\end{equation*}
by \cref{lem:spec-shrink}.  Without conditioning, the worst-case bound at the final width of an $s$-round attempt is
\begin{equation*}
  C_s
  =
  O\!\left(
    \sqrt n\left(\frac53\right)^s
    \polylog\!\left(\frac{n8^s}{\delta}
\right)
  \right).
\end{equation*}
Consequently, for $s\le r_*$,
\begin{equation*}
  \mathbb E[\operatorname{cost}(s)]
  \le
  G_s+\beta_s C_s.
\end{equation*}
The sum of the $G_s$ terms is
$O(\sqrt{\Gamma}\,\polylog(n/(\delta\Delta_{\mathrm{arm}})))$, because
$r_*=O(\log(1/\Delta_{\mathrm{arm}}))$.  Moreover,
\begin{equation*}
  \sum_{s\le r_*}\beta_sC_s
  =
  O\!\left(
    \frac\delta{\sqrt n}
    \sum_{s\ge1}\left(\frac5{24}\right)^s
    \polylog\!\left(\frac{n8^s}{\delta}
\right)
  \right)
  =O(1),
\end{equation*}
which is absorbed because $\Gamma\ge1$.

For $s>r_*$, reaching attempt $s$ implies that attempt $s-1$ was bad. Hence $\Pr[\text{reach }s]\le\beta_{s-1}$, a bound that already suffices for the instance-dependent expectation:
\begin{equation*}
  \sum_{s>r_*}C_s\Pr[\text{reach }s]
  \le\sum_{s\ge2}C_s\beta_{s-1}
  =O\!\left(\frac\delta{\sqrt n}\sum_{s\ge2}\left(\frac5{24}\right)^s\polylog\!\left(\frac{n8^s}{\delta}\right)\right)
  =O(1).
\end{equation*}
In particular, the bad-attempt tail is absorbed by $O(\sqrt\Gamma)$ since $\Gamma\ge1$. Together with the good-path cost this proves the claimed expected-query bound.
\end{proof}

\subsection{Proof of \cref{thm:QBAI}}
\label{app:proof-hidden-best}
\begin{proof}
{
Run $\SpecLocate(\cE,\delta/2)$, and suppose it returns in round $q$ of attempt $s$. Write $I_1,I_2$ for the returned intervals, $w_q=(3/5)^q$ for their common width, and $\ell_1=\min I_1$, $\ell_2=\max I_2$, $\Delta=\ell_1-\ell_2$. The return condition gives $\Delta\ge2w_q$ regardless of whether the intervals are correct. When they do contain the two largest rewards, \cref{thm:spec-locate} also gives $\Delta\ge3\Delta_{\mathrm{arm}}/10$. In that case $p_\star\ge\ell_1$, while $p_j\le\ell_2$ for every $j\ne j^\star$, so the best branch is high-promise and all other branches are low-promise for \texttt{VGTT}.

Start \texttt{VGTT} from the maximally entangled state $\ket\Phi_{RI}$. Choose its test amplitude $a$ with $ma^2\le1/4$ and $2na^2\le\epsilon/8$, where $m=O(\log(1/\Delta))$. On correct intervals, \cref{lem:vt threshold test} gives
\[
 p_{\mathrm{succ}}:=\Pr[F=1]\ge\frac{1-ma^2}{n}\ge\frac1{2n}.
\]
The nonbest branches have total accepted weight at most $a^2$, since each starts with weight $1/n$ and is accepted with probability at most $a^2$. Their weight after conditioning on $F=1$ is therefore at most $a^2/p_{\mathrm{succ}}\le2na^2\le\epsilon/8$.

We use the capped adaptive amplifier described in~\cref{cor:capped-promise-vtaa}, with $p_0=1/(2n)$, trace-distance accuracy $\eta=\epsilon/8$, internal-estimation failure budget $\beta'_q=\delta/(128n8^q)$, and final-herald failure budget $\delta/4$. If the intervals and internal estimates are correct and a herald succeeds, the amplified state is within trace distance $\epsilon/8$ of the normalized $F=1$ component. Tracing out the reference and work registers leaves a selector state whose weight outside $\ket{\phi_{j^\star}}$ is at most $\epsilon/4$, and hence whose fidelity is at least $1-\epsilon$.

For the query bound on correct intervals, note that $p_\star\le\ell_1+w_q$ and $w_q\le\Delta/2$. Thus, for $j\ne j^\star$,
\[
 \ell_1-p_j\ge\Delta,
 \qquad p_\star-p_j\le(\ell_1-p_j)+w_q\le\tfrac32(\ell_1-p_j).
\]
With uniform branch weights, \cref{lem:hidden-stopping} and $p_{\mathrm{succ}}\ge1/(2n)$ yield
\[
 \frac{t_{\mathrm{avg}}}{\sqrt{p_{\mathrm{succ}}}}
 =O\!\left(\left[\Delta^{-2}+\sum_{j\ne j^\star}(\ell_1-p_j)^{-2}\right]^{1/2}\log\frac1a\right)
 =O\!\left(\sqrt\Gamma\log\frac1a\right),
\]
and $t_{\max}=O(\Delta^{-1}\log(1/a))=O(\sqrt\Gamma\log(1/a))$. \cref{cor:capped-promise-vtaa} therefore gives $O(\sqrt\Gamma\,\polylog(n/(\delta\epsilon\Delta_{\mathrm{arm}})))$ queries when the intervals and internal estimates are correct and $q=O(\log(1/\Delta_{\mathrm{arm}}))$.

The same remark permits a deterministic cap on the entire amplifier, including its construction and heralded repetitions. For a return in round $q$ we may take
\[
 B_q=O\!\left(\frac{\sqrt n}{\Delta}\,
 \polylog\!\left(\frac{n8^q}{\delta\epsilon\Delta}\right)\right)
 =O\!\left(\sqrt n\left(\frac53\right)^q
 \polylog\!\left(\frac{n8^q}{\delta\epsilon}\right)\right),
\]
where the second bound uses $\Delta\ge2w_q$. A cap hit is a reported failure. This rule also terminates when incorrect intervals make $p_{\mathrm{succ}}=0$. On correct intervals, inaccurate internal estimates add at most $\beta'_q B_q$ to the expected cost. Summing over the possible return rounds gives
\[
 \sum_{q\ge1}\beta'_q B_q
 =O\!\left(\frac\delta{\sqrt n}\sum_{q\ge1}
 \left(\frac5{24}\right)^q
 \polylog\!\left(\frac{n8^q}{\delta\epsilon}\right)\right)
 =O\!\left(\polylog\!\left(\frac n{\delta\epsilon}\right)\right).
\]

To account for incorrect intervals and late returns, let $r_*$ be the first round with $(3/5)^{r_*}<\Delta_{\mathrm{arm}}/4$. Since we called the locator with budget $\delta/2$, an attempt $s$ is bad with conditional probability at most $b_s=\delta/(128n8^s)$. For $s\le r_*$, correct returns have the instance-dependent cost above; there are at most $r_*$ such attempts. An incorrect return from one of these attempts costs at most $B_s$ and contributes at most $\sum_{s\le r_*}b_sB_s$ in expectation. For $s>r_*$, a good attempt would already have returned, so reaching attempt $s$ implies that attempt $s-1$ was bad. Hence $\Pr[\text{reach }s]\le b_{s-1}$, and the cost of all late returns, correct or otherwise, is at most $\sum_{s>r_*}b_{s-1}B_s$ in expectation. Both sums are $O(\polylog(n/(\delta\epsilon)))$, since $b_s$ decays as $8^{-s}$ while $B_s$ grows as $(5/3)^s$ up to logarithms. Also $r_*=O(\log(1/\Delta_{\mathrm{arm}}))$ and $\Gamma\ge1$, so these terms fit the claimed expected-query bound.

Finally, incorrect intervals occur with probability at most $\delta/2$, internal-estimation failure contributes at most $\sum_{q\ge1}\beta'_q$, and final-herald failure contributes at most $\delta/4$. Their sum is below $\delta$. The locator terminates almost surely by \cref{thm:spec-locate}, and the subsequent capped amplification always terminates. This proves \cref{thm:QBAI}.
}
\end{proof}

\subsection{Proof of \cref{cor:PAC}}\label{sec:proof:cor:PAC}
\begin{proof}
  The argument follows a similar path as in \cite[Corollary~1]{WYLC21}. For completeness, we include the full derivation here. To make the problem non-trivial assume $0<\eps,\delta<1/3$. 
  
  Starting from interval $I_0=[0,1]$, we iteratively apply the $\SpecShrink$ procedure to narrow down the interval containing $p_\star$. We continue this until the interval width is at most $\eps/4$. This happens with $O(\log(1/\eps))$ iterations, each costing $O((\sqrt n/\eps)\polylog(n/(\delta\eps)))$ queries, per \cref{lem:spec-shrink}. By appropriate choice of the failure probabilities for each iteration, the overall failure probability can be kept below $\delta/8$.
  
  Let the last interval obtained from the $\SpecShrink$ procedure be $I=[u,v]$.  If $u\le\eps/2$, then $p_\star\le v\le3\eps/4$. In that case, it is enough to return the known pure state $\ket1_I\ket0_A$. If $u>\eps/2$, then set
$$\ell_1=u,\qquad\ell_2=u-\eps/2>0,\qquad\Delta=\eps/2.$$
When running \texttt{VGTT} for the above choice of $\ell_1$ and $\ell_2$, $p_\star$ will be accepted with high probability, since $p_\star\ge u=\ell_1$. Let $G=\{j:p_j\ge \ell_1-\Delta/2 = u-\eps/4\}$ and $\Pi_G=\sum_{j\in G}\ketbra{\phi_j}$. Therefore, every arm outside $G$ will be rejected with high probability. For any $j\in G$,
$$p_j\ge u-\eps/4\ge p_\star-\eps/2.$$

  Choose the threshold-test error amplitude so that
  $ma^2\le1/4$ and $a^2\le\delta\eps/(512n)$.
  Conditioned on the interval containing $p_\star$,
  \cref{lem:vt threshold test} gives
  \[
    p_{\mathrm{succ}}:=\Pr[F=1]
    \ge\frac{1-ma^2}{n}
    \ge\frac{3}{4n}>\frac1{2n}.
  \]
  Each branch outside $G$ is accepted with probability at
  most $a^2$. Its total unnormalized accepted weight is
  therefore at most $a^2$, and its weight in the normalized
  $F=1$ component is at most
  \[
    \frac{a^2}{p_{\mathrm{succ}}}
      \le2na^2\le\frac{\delta\eps}{256}.
  \]

  Apply \cref{cor:capped-promise-vtaa} with
  $p_0=1/(2n)$, trace-distance accuracy
  $\eta=\delta\eps/256$, internal-estimation failure
  budget $\beta=\delta/8$, and herald failure budget
  $\delta/8$. On a correct interval and successful
  amplification, let $\rho_I$ be the reduced selector state.
  Contractivity of trace distance gives
  \[
    \tr[(I-\Pi_G)\rho_I]
       \le2na^2+\eta\le\frac{\delta\eps}{128}.
  \]
  Measure the reference, arm, and workspace registers in
  fixed rank-one bases. For outcome $Z$, let
  $\ket{\psi_Z}$ be the resulting pure selector state and
  set $q_Z=\bra{\psi_Z}(I-\Pi_G)\ket{\psi_Z}$.
  Since $\mathbb E_Zq_Z\le\delta\eps/128$,
  Markov's inequality gives
  $\Pr_Z[q_Z>\eps/2]\le\delta/64$.
  Otherwise,
  \[
    \rew(\psi_Z)
       \ge(1-q_Z)(p_\star-\eps/2)
       \ge p_\star-\eps.
  \]
  Append a fresh arm register in $\ket0_A$ to obtain the
  pure query state required in \cref{def:hidqmab}.
  Combining the interval, internal-estimation, herald,
  and measurement failure probabilities gives at most
  $\delta/8+\delta/8+\delta/8+\delta/64<\delta$.

  Finally, $$t_{\max}=O(\eps^{-1}\log(1/a)).$$
  The deterministic cap in
  \cref{cor:capped-promise-vtaa} is therefore
  $O((\sqrt n/\eps)\polylog(n/(\delta\eps)))$
  even if the interval is incorrect and
  $p_{\mathrm{succ}}=0$. Together with interval
  location, this proves the expected query bound
  and termination.

\end{proof}

\section{Additional proofs for reversible Markov chains}
\label{app:markov-revisions}

\subsection{Proof of \cref{thm:zero-phase}}
\label{app:markov-zero-phase}

Recall that $\Pi_0$ projects onto $B=0$ and that
$Q_U=(2\Pi_0-I)U$. We first identify the phases on which the test will act. Let
$\{\ket{\phi_j}\}_{j=1}^n$ be an orthonormal eigenbasis of $D_U$,
and set $\ket{a_j}:=\ket{0}_B\ket{\phi_j}_S$. Since $D_U$ is the
block of $U$ corresponding to $B=0$, we have
\[
\Pi_0 U\ket{a_j}
=\ket{0}_B\otimes D_U\ket{\phi_j}_S
=\lambda_j\ket{a_j}.
\]
For $j\le r$, this component is $\ket{a_j}$ itself. Since $U$
preserves norm, there is no component outside $B=0$. Thus
$U\ket{a_j}=\ket{a_j}$ and $Q_U\ket{a_j}=\ket{a_j}$, so
$\ket{a_j}$ has phase zero.

For $j>r$, set $s_j:=\sqrt{1-\lambda_j^2}$ and let
\[
\ket{b_j}:=\frac{(I-\Pi_0)U\ket{a_j}}{s_j}.
\]
Then $U\ket{a_j}=\lambda_j\ket{a_j}+s_j\ket{b_j}$. Since $U^2=I$,
it follows that $U\ket{b_j}=s_j\ket{a_j}-\lambda_j\ket{b_j}$.
The reflection $2\Pi_0-I$ fixes $\ket{a_j}$ and negates
$\ket{b_j}$. Hence the plane
$\cK_j:=\operatorname{span}\{\ket{a_j},\ket{b_j}\}$ is invariant
under $Q_U$, and in the ordered basis $\{\ket{a_j},\ket{b_j}\}$,
\[
Q_U\big|_{\cK_j}
=
\begin{pmatrix}
	\lambda_j & s_j\\
	-s_j & \lambda_j
\end{pmatrix}.
\]
Its eigenvalues are $\lambda_j\pm i s_j=e^{\pm i\theta_j}$, so its
two eigenphases are $\pm\theta_j$.

Initialize $B$ in $\ket{0}$ and prepare $S$ and an $n$-dimensional
reference register $R$ in the maximally entangled state
\[
\ket{\Phi_n}_{RS}
:=\frac{1}{\sqrt n}\sum_{x=1}^n\ket{x}_R\ket{x}_S.
\]
By \cref{lem:uniform-eigenbasis}, the joint state of $R$, $B$, and
$S$ can be written as
\[
\frac{1}{\sqrt n}\sum_{j=1}^n
\ket{\phi_j^*}_R\ket{a_j}_{BS},
\]
where the conjugate is taken in the computational basis.
We call the $j$th term in this sum branch $j$. Each branch has
initial weight $1/n$.

We apply QPE to $Q_U$ on $B\otimes S$, leaving $R$ untouched.
With a $t$-qubit phase register $T$, there are $N_t:=2^t$
possible estimates. One QPE run passes when its estimate is zero.

We run the stages for $t=2,3,\ldots$, up to and including the first
$t$ for which $N_t\ge 2\pi/\underline\theta$. Let $N_{\max}$ denote
the grid size at that stage. At each stage, we run QPE $L$ times, each with a
fresh phase register, where $L \geq 2$ is the smallest integer satisfying
\[
4^{-L}\le\frac{\epsilon}{2n}.
\]
A flag qubit records whether all $L$ estimates are zero. We apply
each subsequent stage only if all earlier flags indicate success.
No phase register or flag is measured, so the procedure remains
coherent for amplitude amplification.

\begin{lemma}[Acceptance and stopping time on each branch]
\label{lem:markov-zero-phase-technical}
Every branch with $j\le r$ passes all stages with certainty.
For $j>r$, the probability of passing all stages is at most
$4^{-L}$, and the expected squared stopping time on branch $j$
is $O(L^2/\theta_j^2)$.
\end{lemma}

\begin{proof}
For $j\le r$, the phase is zero. By \cref{lem:QPE}, every QPE run
on this branch returns zero with certainty.

For $j>r$, consider either eigenvalue $e^{\pm i\theta_j}$ of
$Q_U$ on $\cK_j$. Taking $y=0$ in \cref{lem:QPE}, the probability
of a zero estimate is
\[
\left|\frac{1}{N_t}\sum_{m=0}^{N_t-1}e^{\pm i m\theta_j}\right|^2
=\frac{\sin^2(N_t\theta_j/2)}{N_t^2\sin^2(\theta_j/2)}
\le \frac{\pi^2}{N_t^2\theta_j^2}.
\]
Here we used $\sin(\theta_j/2)\ge\theta_j/\pi$. Thus, once
$N_t\theta_j\ge2\pi$, the probability that one QPE run returns zero is at most $1/4$.
The same bound holds for any state in $\cK_j$: the two eigenvectors give
the same probability, and their contributions to the zero estimate
are orthogonal.

For a branch with $j>r$, consider a stage at which
$N_t\theta_j\ge 2\pi$. Even conditional on 
all preceding QPE runs passing, including those in the current stage,
the state on $B\otimes S$ remains supported on $\cK_j$.
Each such run therefore passes with conditional probability at most $1/4$.
Thus, given that the branch reaches this stage, the probability
that all $L$ tests pass is at most $4^{-L}$.
In particular, $N_{\max}\theta_j\ge2\pi$, so the probability of
passing all stages is at most $4^{-L}$.

One QPE run at stage $t$ uses $O(N_t)$ controlled applications
of $Q_U$. Since $N_t$ doubles at each stage and each stage uses $L$
runs, the total query cost through stage $t$ is $O(LN_t)$. Thus
$t_{\max}=O(L/\underline\theta)$, since $N_{\max}=O(1/\underline\theta)$.
For $j>r$, the first stage satisfying $N_t\theta_j\ge2\pi$ has
$N_t=O(1/\theta_j)$, so the total cost through that stage is
$O(L/\theta_j)$. The probability of reaching the $h$th subsequent
stage is at most $4^{-Lh}$, and the cost through that stage
is $O(2^hL/\theta_j)$. Since $\sum_{h\ge0}4^{(1-L)h}=O(1)$, the
expected squared stopping time on branch $j$ is $O(L^2/\theta_j^2)$.
\end{proof}

\begin{proof}[Completion of the proof of \cref{thm:zero-phase}]
Each branch has initial weight $1/n$, and the $r$ branches with
phase zero reach the last stage. 
Averaging the bounds on the expected squared stopping time
over the initial branch weights therefore gives
\[
t_{\mathrm{avg}}^2
=O\!\left(
\frac{L^2}{n}
\left[
\frac{r}{\underline\theta^2}
+\sum_{j=r+1}^n\frac{1}{\theta_j^2}
\right]
\right).
\]

Let $p_{\mathrm{succ}}$ be the probability of passing all stages.
Since each branch has initial weight $1/n$ and every branch with
$j\le r$ passes with certainty, $p_{\mathrm{succ}}\ge r/n$.
When all stages pass, the output state on $S$ is a mixture over the
branches, since their reference states in $R$ are orthogonal. The branches
with $j>r$ have total initial weight $(n-r)/n$, and each passes all
stages with probability at most $4^{-L}$. Their total weight $w$ in
the conditional output therefore satisfies
\[
w \le \frac{(n-r)4^{-L}}{n\,p_{\mathrm{succ}}}
\le \frac{n}{r}\,4^{-L}
\le \frac{\epsilon}{2}.
\]
Removing these branches and renormalizing leaves a state supported
on $\cG_U$. Its trace distance from the conditional output is at
most $w$, and hence at most $\epsilon/2$.

Finally, apply part~(1) of \cref{thm:vtaa-vtae} using the capped
procedure of Remark~B.5 with $p_0=r/n$ and trace-distance accuracy
$\epsilon/2$. Choose the parameters so that the
probability that any amplitude estimate is inaccurate is at most
$\beta=\delta r/(4n)$. When the estimates are accurate, the procedure
reports success with probability at least $1-\delta/2$ and, on
success, prepares a state within trace distance
$\epsilon/2$ of the normalized component that passes
all stages. Thus the total failure probability is at most
$\beta+\delta/2<\delta$.

Discarding the other registers cannot increase trace distance.
Since the component that passes all stages has reduced state on $S$
within trace distance $w\le\epsilon/2$ of a state
supported on $\cG_U$, the triangle inequality gives the claimed
error $\epsilon$ on $S$.

When the internal estimates are accurate, the query cost is
\[
  \widetilde O\!\left(t_{\max}
     +\frac{t_{\mathrm{avg}}}{\sqrt{p_{\mathrm{succ}}}}\right)
  =
  \widetilde O\!\left(
     \left[\frac1{\underline\theta^2}
     +\frac1r\sum_{j=r+1}^n\frac1{\theta_j^2}\right]^{1/2}
  \right),
\]
using $p_{\mathrm{succ}}\ge r/n$ and
$L=O(\log(n/\epsilon))$. Remark~B.5 caps each run
at $C_0=\widetilde O(t_{\max}\sqrt{n/r})$ queries. Inaccurate
estimates therefore contribute at most
$\beta C_0=\widetilde O(t_{\max})$ to the expectation.
Each controlled use of $Q_U$ or $Q_U^\dagger$ requires one
controlled query to $U$. This gives \eqref{eq:zero-phase-complexity}.
\end{proof}
    
\subsection{Simulation for \cref{cor:markov-direct}}
\label{app:markov-simulation}
Write $g=1-\lambda_2$, $G=\sqrt{\Gamma_{\mathrm{gs}}}$. We use neither $g$ nor $G$ as
an input. In attempt $s=0,1,\ldots$, start a fresh run of
\cref{thm:ground} with both failure probability and infidelity
parameter set to $\eta_s=\delta\epsilon^2\,2^{-s-5}$.
Allow at most $B_s=2^s$ evolution queries. If the run would exceed
this cap or reports failure, discard it and begin the next attempt.
Otherwise, return its output state. 
Put $\nu_s=\eta_s/B_s$. For each requested controlled evolution or
inverse $W$, use fresh zeroed ancillas and the fixed-time simulation
of~\cite{GSLW19} with block error at most $\nu_s^2/2$. This costs
$O(\log(B_s/\eta_s))$ block-encoding queries. If $V$ is the simulation
unitary and $K$ its zero-ancilla block, then for every normalized
input $\ket\psi$,
\[
  \bigl\|V(\ket0\otimes\ket\psi)-\ket0\otimes W\ket\psi\bigr\|^2
  =2-2\operatorname{Re}\bra\psi W^\dagger K\ket\psi
  \le \nu_s^2.
\]
The same bound holds with a reference register. Padding stopped
branches with identities and replacing the at most $B_s$ queries
one at a time gives trace distance at most $B_s\nu_s=\eta_s$
between the exact and simulated runs, including their classical
records. For a returned state $\rho$, write
$\ell(\rho)=1-\bra{\sqrt\pi}\rho\ket{\sqrt\pi}$; assign zero loss
to an attempt that does not return a state. With exact queries,
the expected loss in this attempt is at most $2\eta_s$: successful
outputs have loss at most $\eta_s$, and the failure probability is
at most $\eta_s$. The loss is the expectation of the bounded
observable that tests for a return and then projects onto the
orthogonal complement of $\ket{\sqrt\pi}$. The simulated expected
loss is therefore at most $3\eta_s$. Since trace distance from
$\ket{\sqrt\pi}$ is at most $\sqrt{\ell(\rho)}$, the probability
of ever returning a state at distance greater than $\epsilon$ is
at most $\sum_{s\ge0}3\eta_s/\epsilon^2<\delta$.

It remains to bound the expected cost. Put
$A=\log(n/(\delta\epsilon g))$. By \cref{thm:ground}, the expected
number of exact queries in the uncapped run of attempt $s$ is at
most $M_s=O(G(A+s)^d)$ for a fixed $d$. Since $G\le\sqrt{n-1}/g$,
there is an $s_*=O(A)$ with $2^{s_*}=O(G A^d)$ such that
$M_s\le 2^s/8$ for all $s\ge s_*$: at that scale the exponential
cap dominates the polynomial in $s$. By Markov's inequality, the
conditional probability of needing another attempt is then at most
$1/8+2\eta_s<1/4$, including reported failure and simulation error.
Fresh starts give $\Pr[\text{reach }s_*+h]\le4^{-h}$. Each attempt
costs $O(2^s(A+s))$ block-encoding queries. Summing the doubling
costs before $s_*$ and the geometric tail thereafter gives
$O(G A^{d+1})$ expected queries and almost-sure termination.
This is the claimed bound up to logarithmic factors.

\subsection{A reversible chain with one slow mode}

\begin{lemma}[A two-block chain with one slow mode]
\label{lem:markov-two-block-example}
Let $n\ge4$, and partition $[n]$ into two nonempty sets $A$ and $B$.
Let $\pi$ be any strictly positive distribution on $[n]$ with
$\pi(A)=\pi(B)=1/2$. For every $\eta\in(0,1)$, there is an ergodic,
lazy, reversible Markov chain with stationary distribution $\pi$
and eigenvalues
\[
  1,\qquad 1-\frac{\eta}{2},\qquad
  \underbrace{\frac12,\ldots,\frac12}_{n-2\text{ times}}.
\]
\end{lemma}

\begin{proof}
From state $x$, the chain stays at $x$ with probability $1/2$.
With probability $(1-\eta)/2$, it draws a state from $\pi$
conditioned on the block containing $x$. With the remaining
probability $\eta/2$, it draws a state from $\pi$ without
conditioning. Since each block has $\pi$-mass $1/2$, the transition
probabilities are
\[
  P_{xy}
  =\frac12\mathbf{1}_{\{x=y\}}
   +(1-\eta)\pi_y\mathbf{1}_{\{x,y\text{ are in the same block}\}}
   +\frac{\eta}{2}\pi_y.
\]
Multiplying by $\pi_x$ gives an expression symmetric in $x$ and $y$,
so $P$ is reversible with stationary distribution $\pi$. The chain
is lazy because $P_{xx}\ge1/2$, and it is ergodic because
$P_{xy}\ge\eta\pi_y/2>0$ for every $x,y$.

It remains to compute the eigenvalues. The constant function has
eigenvalue $1$. Now let $h$ equal $1$ on $A$ and $-1$ on $B$.
Staying at $x$ or drawing from the same block leaves $h$ unchanged.
A draw from $\pi$ has mean $\pi(A)-\pi(B)=0$ for $h$. Hence
\[
  Ph=\left(1-\frac{\eta}{2}\right)h.
\]
Finally, consider any function $f$ whose mean is zero on each block:
\[
  \sum_{x\in A}\pi_x f(x)=\sum_{x\in B}\pi_x f(x)=0.
\]
Both ways of drawing a new state then give mean zero for $f$, so
$Pf=f/2$. These two independent constraints define a subspace of
dimension $n-2$, which accounts for all remaining eigenvalues.
\end{proof}

For $\eta=1/n$, we have $1-\lambda_2=1/(2n)$ and
\[
 \theta_2=2\arcsin\!\left(\frac{1}{2\sqrt n}\right)
          \ge \frac{1}{\sqrt n},\qquad
 \theta_2=\Theta(n^{-1/2}),\qquad \theta_j=\pi/3\quad(j\ge3).
\]
Hence $n_{\mathrm{eff}}^{\mathrm{MC}}=1+(n-2)(3\theta_2/\pi)^2=\Theta(1)$.

There is also a simple initialization specific to this family. Fix any
state $x$. One call to $O_P$ prepares the row state
$|p_x\rangle=\sum_y\sqrt{P_{xy}}\,|y\rangle$ in the second register.
For $y$ in the block $C(x)$ containing $x$, the transition formula gives
$P_{xy}\ge(1-\eta/2)\pi_y$. Consequently,
\[
 \langle\sqrt\pi|p_x\rangle
 \ge \sqrt{1-\eta/2}\sum_{y\in C(x)}\pi_y
 =\tfrac12\sqrt{1-\eta/2}.
\]
Write $q=|\langle\sqrt\pi|p_x\rangle|^2\ge(1-\eta/2)/4\ge1/8$.
Use the row state as the system register and initialize $B$ in
$\ket0$. At the finest grid of Appendix~\ref{app:markov-zero-phase},
accept only if all $L$ QPE estimates are zero. The stationary component
passes with certainty, and the total nonstationary weight before
normalization is at most $(1-q)4^{-L}$. Conditional on acceptance,
the joint state is therefore within trace distance
\[
  \sqrt{\frac{(1-q)4^{-L}}{q}}\le\sqrt7\,2^{-L}
\]
of $\ket0_B\ket{\sqrt\pi}_S$. Choose
$L=\lceil\log_2(\sqrt7/\epsilon)\rceil$ and restart on rejection.
Each attempt succeeds with probability at least $q$. Thus, for
$\eta=1/n$ and $\underline\theta=1/\sqrt n$, the expected number
of transition-oracle queries is $\tO(\sqrt n)$.

\section*{AI Methodology Statement}
The high-level ideas and many key ideas are generated by human, particularly the  formulation of the \HidQMAB{} problem,   the connection between the ground state preparation and quantum best-arm identification,  the uniform initialization and branch-preserving Grover iterate. The connection to Markov-chain results in \cref{sec:markov},  and the technical details of  lifting the oracle-based QMAB algorithm to hidden basis in \cref{sec:QMAB} and the technical details of the analysis of QMAB with initial state in \cref{sec:warm} are developed by the use of LLMs (ChatGPT-5.6 Pro and ChatGPT-6). The textual contents of this paper are written by the authors polished by the help of LLMs. The authors verified the correctness and originality of all content, including references. 

\bibliography{references}
\bibliographystyle{alpha}

\end{document}